\documentclass[11pt]{article}

\PassOptionsToPackage{authoryear}{natbib}

\usepackage[authoryear]{natbib}
\usepackage[margin=1.0in]{geometry}

\usepackage{xcolor}
\usepackage[utf8]{inputenc}
\usepackage[T1]{fontenc}    
\usepackage[hidelinks]{hyperref}
\usepackage{url}            
\usepackage{booktabs}       
\usepackage{amsfonts}      
\usepackage{nicefrac}       
\usepackage{microtype}     
\usepackage{enumitem}
\usepackage{amsmath}
\usepackage{amsthm}
\usepackage{bbm}
\usepackage{graphicx}
\usepackage{subcaption}
\usepackage{datetime2}
\usepackage{setspace}
\usepackage{rotating}
\usepackage{comment}
\usepackage{listings}
\usepackage{multirow}
\usepackage{tcolorbox}
\usepackage{tikz}
\usepackage{comment}
\usetikzlibrary{arrows.meta, decorations.pathreplacing, calc}

\usepackage{newtxtext}
\usepackage{newtxmath}
\DeclareMathSizes{5}{5}{3.5}{2.5}

\newtheorem{proposition}{Proposition}

\newtheorem{definition}{Definition}

\newcommand{\monthyear}{\DTMenglishmonthname{\the\month} \the\year}

\newcommand{\hDelta}{\hat{\Delta}}

\makeatletter
\let\old@makefntext\@makefntext
\renewcommand{\@makefntext}[1]{\setstretch{1}\old@makefntext{#1}}
\makeatother

\date{}

\title{\textbf{Forecast Information:  A Practitioner's Guide to \\ Incorporating AI Predictions Into Empirical Measurement}\thanks{\protect\setstretch{1}Taubinsky conducted this work as a Scholar at Amazon. We thank the Weblab team --- especially Stefan Hut, Mahnaz Islam, Lorenzo Masoero, and James McQueen --- and the Audible AERO team --- especially Bennett Chiles, Sourobh Ghosh, Josub Jung, and Swetha Pola --- for helpful comments and suggestions.  Email: Kessler: \texttt{rykessle@amazon.com}, Taubinsky: \texttt{dmitry.taubinsky@berkeley.edu}.}}

\author{%
\begin{tabular}{ccc}
   Ryan Kessler & Dmitry Taubinsky \\
   \emph{Amazon} & \emph{UC Berkeley} 
\end{tabular}
}

\begin{document}

\maketitle

\begin{abstract}
\begin{spacing}{0.95}
Evaluating product changes using A/B tests, conjoint analyses, and quasi-experiments is time-consuming, expensive, and often still leaves a meaningful margin for error. We develop a statistical framework for using auxiliary forecasts, such as those produced by agentic AI, to augment these empirical analyses. We characterize the optimal use of the forecasts, both in isolation and in combination with empirical estimates. To compare the value of different forecasting methodologies, we introduce \emph{forecast information} as the fraction of the variation in the forecasts attributable to the underlying true values of the product changes, and provide a method for estimating it from a small set of population moments. We show that forecast information is a sufficient statistic for the value of the auxiliary forecasts in prediction and --- under joint normality of true values and forecasts --- in decision making, with higher forecast information implying greater value. We apply our framework to agentic AI forecasts of the impacts of over 1,500 product changes evaluated via A/B tests at Amazon. Forecast information increases with model capability and with access to in-context examples from other A/B tests. Augmenting A/B test estimates with forecasts from a higher-capability model given such examples improves prediction accuracy and decision making as much as increasing each A/B test's sample size by 38 percent and 37 percent, respectively.
\end{spacing}
\end{abstract}

\clearpage

\section{Introduction}

Firms are increasingly using auxiliary forecasts to complement or substitute for empirical measurement of the value of product changes. This is in part because various forms of empirical measurement --- A/B tests, conjoint analyses, or quasi-experimental methods --- are time-consuming, expensive, and often still leave a meaningful margin for error. Recent work from both industry and academia has used human experts, machine learning, and agentic AI to forecast the value of advertising campaigns \citep{gordon2026}, marketing interventions \citep{huang2024, benomar2026, hut2026}, user-experience changes \citep{li2026, lu2026, rieder2026}, and the outcomes of social science and economics experiments \citep{dellavigna2018, chen2025, ashokkumar2026, dellavigna2026, horton2026, vivalt2026}. Yet how to combine such forecasts with experimental evidence under explicit assumptions remains an open and consequential problem for practitioners \citep{chou2026}.

Whether such forecasts can improve measurement depends on how much they reveal about the true underlying values, a property that many commonly-used measures of forecast quality fail to capture. Forecast unbiasedness, for instance, is neither necessary nor sufficient. A forecast that always exaggerates true values by a factor of two is biased for every product change but still perfectly identifies the highest-value changes. By contrast, a forecast that is unbiased for every change but driven almost entirely by noise can be useless in identifying the highest-value changes.\footnote{Forecast bias can also reflect a forecaster's objective rather than error. For example, a Bayesian forecaster whose raw assessment of a product change would otherwise be unbiased can choose to shrink that assessment toward a prior, deliberately trading an increase in bias for a reduction in variance to minimize mean squared prediction error.} Comparing forecasts to the empirical estimates of values can be equally misleading. The noisier the empirical estimates, the worse even a perfect forecast will appear to perform, making such comparisons as much a reflection of the noise in the empirical estimates as of the quality of the forecasts. A biased but highly informative forecast may appear to match empirical estimates worse than a completely uninformative one. The firm's objective is therefore to extract the \emph{information content} of a forecast, not to take the forecast at face value.

In this paper, we formalize this idea in a statistical model of empirical estimates and auxiliary forecasts. In the model, a firm observes an empirical estimate and an auxiliary forecast as independent signals of a single underlying value. We allow the forecasts to be biased, including in terms of levels (systematically over- or under-estimating values) and scale (exaggerating or attenuating differences between values). We characterize the optimal use of the forecasts by deriving the best linear predictor of the underlying value, both when the firm uses the forecast alone and when it combines the forecast with available empirical data. The model imposes minimal parametric structure and is agnostic about how the empirical estimates and forecasts are constructed, making it broadly applicable. 

We define \emph{forecast information} as the fraction of the variation in forecasts across product changes attributable to the true underlying values. If the true values of the product changes were known, it would be the $R^2$ in a linear regression of the forecasts on the true values. Unlike the other measures of forecast quality discussed above, it is invariant to level bias in the forecasts and is not confounded by noise in the empirical estimates. 

Forecast information characterizes the benefits of leveraging the forecasts in point estimation and decision making. For point estimation, forecast information is a sufficient statistic for the reduction in mean squared error (MSE) from using the forecast to form a linear prediction. We show that focusing on linear predictors is robustly optimal, with no other predictor able to guarantee a lower MSE given only first and second moments of the distribution of true values. For decision making, an analogous result holds under the additional assumption that the true values and forecasts are jointly normally distributed: forecast information is a sufficient statistic for the value of launch decisions, with greater forecast information implying greater expected decision value. More generally, when a lower-information forecast can be represented as a higher-information forecast plus independent noise, we show that a forecasting method with higher forecast information yields at least as high expected decision value.

We then show that forecast information can be estimated from a small set of population moments. Forecast information is a function of just two population quantities: the correlation between the forecasts and the empirical estimates, and the signal-to-noise ratio of the empirical estimates. Replacing these quantities with their sample analogues yields a consistent estimator that is straightforward to take to data.

We illustrate our framework using agentic AI forecasts of the impacts of over 1,500 product changes evaluated via A/B tests at Amazon, and find that the forecasts contain information about the true impacts. We vary the forecasts along two dimensions. The first is model capability. We use two off-the-shelf large language models (LLMs) that differ in reasoning depth and cost. The second is access to in-context examples. For each model, we construct forecasts with and without access to a small set of historical examples. We find that the forecasts are informative about the true impacts, with estimated forecast information ranging from $0.15$ to $0.43$ across this model-by-example grid. In-context examples substitute for model capability: a small set of such examples closes most of the performance gap that would otherwise require a more capable model. The incremental benefit of combining the forecasts with the A/B tests is comparable to increasing each test's sample size by $9$ to $38$ percent. 

Despite the information content that we estimate, the forecasts match the sign of the A/B test estimates only about half the time, demonstrating limitations of sign-based measures of forecast quality used widely in the literature (e.g., \citet{chen2025, benomar2026, hut2026, li2026, rieder2026}). In our context, the true impacts are widely dispersed, so most of the information content of the forecasts lies in accurately predicting impacts that are large in absolute value. Forecast information captures this, placing relatively large weight on correctly predicting whether a feature will have a large positive or negative effect and relatively little weight on correctly predicting whether a near-zero effect is ultimately positive or negative. Sign-based measures do not make this distinction.

Our work contributes to a growing literature on leveraging auxiliary forecasts to improve empirical measurement. Recent work develops machine learning and agentic AI systems to construct forecasts of impacts, correct systematic biases in forecasts, and incorporate forecasts into empirical measurement \citep{huang2024, broska2025, chen2025, benomar2026b, zhang2025agentic, arbour2026, ashokkumar2026, gordon2026, Haq_etal2026, li2026, lu2026, persson2026, schultzberg2026, vivalt2026}. Our contribution is complementary. Rather than studying the construction or calibration of forecasts, we study how to evaluate their benefits in empirical measurement. Building on classical tools from best linear prediction and shrinkage estimation, we provide a statistical framework that defines what it means for a forecast to be informative and show that forecast information determines their measurement benefits. More generally, our framework characterizes the value of combining multiple noisy measurements under only simple moment conditions, extending related approaches beyond fully-specified parametric models (e.g., \citet{angrist2017, angrist2024}).

\section{Intuition and Practical Implementation}

Before formally presenting our model and results, we provide plain-language intuition for our approach and how to apply it in practice. Some readers may prefer to skip this section. For concreteness, we present the intuition in the context of A/B tests (our empirical application), though as the rest of the paper makes clear, similar approaches could be applied to conjoint analyses or quasi-experimental studies.

Consider a firm that wants to estimate the value of proposed product changes and decide which ones to launch. For historical product changes, the firm observes an A/B test estimate, its standard error, and an auxiliary forecast --- such as a prediction from human experts or agentic AI --- formed before the corresponding A/B test result was observed. For new product changes, the firm observes the forecast and may also observe an A/B test estimate and its standard error. 

We define \emph{forecast information} as the share of variation in the forecasts across product changes that would be explained by a regression of the forecasts on the true values. Because the true values are not observed directly, this regression cannot be run in practice. It nevertheless illustrates what we aim to measure. 

Forecast information can be estimated from the A/B test and forecast data for historical product changes. A/B test estimates vary for two reasons: true values differ across product changes, and estimates contain sampling error. We define \emph{A/B test information} as the share of this variation attributable to real differences in true values rather than sampling error, which can be estimated as the share of the variance of the A/B test estimates that remains after subtracting the average squared standard error. We show that forecast information equals the squared forecast-estimate correlation divided by A/B test information. So, for example, A/B test information of 0.50 and a squared correlation of 0.20 imply forecast information of 0.40. 

Estimates of forecast information can then be used to estimate the value of new product changes, both when using the forecast alone and when combining it with an A/B test estimate. When using the forecast alone, we show how historical A/B test estimates can be used to transform the forecast into an unbiased estimate of the true value. Forecast information then equals the weight that the best linear predictor places on this debiased forecast, rather than the historical mean. When an A/B test estimate is also available, the best linear predictor combines that estimate with the forecast-based prediction. Holding fixed the product environment and A/B test precision, it places more weight on the forecast-based prediction when forecast information is higher.

Estimates of forecast information can also be used to measure the value of different forecasts for prediction and decision-making. Holding fixed the product environment and A/B test precision, the predictive gain from combining the A/B test estimate with the forecast-based prediction, measured as the percent reduction in mean-squared prediction error (MSE), is characterized by forecast information. Forecast information similarly characterizes the decision-making benefits. Consider a firm that decides whether to launch a product change based on the best linear predictor combining the A/B test estimate and the forecast-based prediction. The firm earns the change's true value minus the launch cost if it launches and zero otherwise. Holding fixed the distribution of product values, A/B test precision, and launch cost, the firm's expected net value from using the forecast is characterized by forecast information.

Estimates of forecast information also have a direct sample-size interpretation. Because sampling variance in standard A/B tests falls in inverse proportion to sample size, adding a forecast with information of 0.40 to an experiment with A/B test information of 0.50 produces the same MSE for the best linear predictor as increasing the experiment's sample size by 67 percent. Thus, for best linear prediction, an experiment with 10{,}000 observations and the forecast is equivalent to an experiment with approximately 16{,}700 observations and no forecast. Under the additional normality assumptions, the two approaches also yield the same expected net value under the optimal launch rule.

Applying these results requires four checks. First, the forecasts and A/B tests must measure the same outcome for the same population and time horizon. Second, the A/B test estimates must not systematically overstate or understate true values, and their standard errors must accurately measure sampling noise. Third, the two types of error must be unrelated: the forecast must not incorporate sampling noise from the corresponding A/B test. Fourth, the relationship between forecasts and true values estimated from historical product changes must remain stable for the product changes to which the forecasts will be applied.

\section{Model and Theoretical Results}
\label{sec:model}

\subsection{Setup}
\label{sec:model_setup}

We consider a firm that needs to estimate the value of product changes such as changes in the user experience, pricing, marketing, or subscription offerings. We index these changes by $i \in \{1,...,N\}$. The firm's objective is to identify and implement the highest-value changes. The true values $\Delta_i$ vary across product changes according to a distribution $G$, with mean $\mu$ and variance $\sigma^2$:

\begin{equation}
    \Delta_i \sim G \: \: \text{with} \: \: E\left(\Delta_i\right) = \mu, \text{Var}\left(\Delta_i\right) = \sigma^2 \label{eq:prior}
\end{equation}

\noindent
We make no assumptions regarding the parametric form of the distribution $G$. 

To learn about the value of the product changes, the firm collects empirical data. The data could come from A/B tests, conjoint analyses, or quasi-experimental designs. The data deliver an unbiased estimate $\hat{\Delta}_i$ of $\Delta_i$, with sampling variance $\tau_i^2$ (i.e., the standard error squared). Motivated by the central limit theorem, we assume: 

\begin{equation}
\hat{\Delta}_i \mid \Delta_i,\tau_i^2 \sim N(\Delta_i,\tau_i^2) \label{eq:ab_sampling}
\end{equation} 

\noindent
The special case where the firm collects no empirical data for a product change is nested by $\tau_i^2 \rightarrow \infty$. 

The firm can also collect auxiliary forecasts of the product changes' values. Because the empirical estimate $\hat{\Delta}_i$ is often noisy --- with sampling variance $\tau_i^2$ large relative to the variance of $\Delta_i$ --- the forecasts may serve as complements to the empirical data, or as substitutes when empirical data are particularly costly to obtain. We are agnostic about how exactly these forecasts are generated. While our empirical application focuses on agentic AI \citep{ashokkumar2026, benomar2026, hut2026}, the firm could leverage alternative methodologies such as human experts \citep{dellavigna2018, bernard2024, dellavigna2026} or machine learning \citep{gordon2026}. 

We consider the linear projection of the forecasts onto the true values:

\begin{equation}
    \hat{\Delta}_{iA} = \alpha_0 + \alpha_1 \Delta_i +u_{iA}\label{eq:forecast_mc_1} 
\end{equation}

\noindent where $\text{Cov}(u_{iA},\Delta_i)=0$. This projection is always well defined and represents the best linear approximation to the relationship between the forecasts and true values. It does not require $E\big(\hDelta_{iA}\vert \Delta_i\big)$ to be linear in $\Delta_i$. 

The parameter $\alpha_0$ captures systematic bias in the forecasts, while the parameter $\alpha_1$ captures the extent to which the forecasts exaggerate or attenuate \emph{differences} in true values. We define $\sigma_A^2:=\text{Var}(u_{iA})$ as the variance of the idiosyncratic noise in the forecasts unrelated to the true values.

We assume that the empirical estimate and the forecast provide independent information about the true value:
\begin{equation}
    \hat{\Delta}_i \perp \hat{\Delta}_{iA} \: | \:  \Delta_i \label{eq:independence}
\end{equation}
This assumption is naturally satisfied when the firm constructs the forecasts using only information obtained before empirical data collection for the specific product change, such as historical empirical data or descriptions of the product changes. It may be violated when the firm constructs the forecasts based on the empirical data collected for the product change. 

\subsection{Defining Forecast Information and Using it for Prediction}
\label{sec:model_information}

Toward the firm's objective of identifying the highest-value product changes, auxiliary forecasts are only valuable to the extent that they help the firm distinguish between high- and low-value changes.

The firm does not care about commonly-used measures of forecast quality per se. To see this, consider three stylized forecasts:

\vspace{-1pc}
\begin{align}
    \hat{\Delta}_{iA} &= - \Delta_i \\
    \hat{\Delta}_{iA} &= 100 + \Delta_i \\
    \hat{\Delta}_{iA} &= \Delta_i + \varepsilon_{iA}  \: \: \text{with} \: \: E(\varepsilon_{iA} | \Delta_i) = 0, \text{Var}(\varepsilon_{iA} | \Delta_i) = \sigma_A^2 \gg \sigma^2
\end{align}
The first two forecasts are perfectly informative about the true values. Their errors are entirely systematic. The first reverses differences in values across product changes, while the second overestimates values by a constant. Once these distortions are estimated and corrected, each perfectly identifies every true value $\Delta_i$.

The third forecast is less informative about the true values. It is driven mostly by noise, with idiosyncratic errors $\varepsilon_{iA}$ that cannot be learned or corrected. 

Traditional measures of forecast quality can easily fail to capture these differences in informativeness because they do not distinguish between systematic biases in the forecasts $(\alpha_0, \alpha_1)$ and idiosyncratic forecast noise $\sigma_A^2$. For example, forecast bias ranks the third forecast above the first two; sign agreement with the empirical estimates, $\boldsymbol{1}\big(\text{sign}(\hat{\Delta}_{iA}) = \text{sign}(\hat{\Delta}_{i})\big)$, can rank the third above the first; and squared error from the empirical estimates $(\hat{\Delta}_{iA} - \hat{\Delta}_i)^2$ can rank the first above the second. 

Motivated by this distinction, we define \emph{forecast information} as the fraction of observed forecast variation attributable to variation in the true values in the linear projection defined in equation \eqref{eq:forecast_mc_1}. That is, we define forecast information as the $R^2$ in a regression of forecasts on true values. 
\vspace{0.5pc}
\begin{definition}[\textbf{Forecast information}]
Forecast information is 
\begin{equation}
\rho_A:= \frac{\text{Var}\left(\alpha_0+\alpha_1\Delta_{i}\right)}{\text{Var}\left(\hat{\Delta}_{iA}\right)} = \frac{\alpha_1^2 \sigma^2}{\text{Var}\big(\hDelta_{iA}\big)}
\end{equation}
\end{definition}

Forecast information has three important features.  First, like any $R^2$ statistic, it is bounded on $[0,1]$.  When forecast information is 1, all variation in forecasts corresponds to variation in true values.  When $\rho_A = 0$, there is no linear relationship between forecasts and true values. Second, it is invariant to level bias $\alpha_0$. So, for example, forecasts that systematically overestimate the level of values may still have high forecast information. Third, it is increasing in the variance of true values $\sigma^2$. When $\sigma^2 = 0$, all product changes have the same value and $\rho_A = 0$. In this case, the firm's estimation problem reduces from learning $N$ true values to learning their mean $\mu$, and change-level forecasts have little to offer beyond what could be learned from an overall empirical estimate or forecast.

\vspace{0.5pc}
In what follows, we use $BLP(\hDelta_{iA})$ and $BLP(\hDelta_i,\hDelta_{iA})$ to denote, respectively, the best linear predictor of the true effect $\Delta_i$ given only $\hDelta_{iA}$
 or given both $\hDelta_{iA}$ and $\hDelta_i$. We define a debiased analogue of the forecast:

 \begin{definition}
For $\alpha_1 \not = 0$, the debiased forecast is given by: 
\begin{equation}
\hDelta_{iA}^d := \frac{\hDelta_{iA}-\alpha_0}{\alpha_1}
\end{equation}
 \end{definition}

We now introduce basic properties of forecast information, which follow directly from familiar properties of regression statistics.
\begin{proposition}[\textbf{Properties of forecast information}]\label{prop:forecast_info}
Under equations (\ref{eq:prior}) through (\ref{eq:independence}), 

\begin{enumerate}
    \item Forecast information can alternatively be expressed as
\begin{equation}
    \rho_A = \text{Corr}\big(\Delta_i, \hDelta_{iA}\big)^2  \label{eq:rho}
\end{equation}
or as
\begin{equation}
    \rho_A = \frac{\text{Var}\left(\text{BLP}\big(\hDelta_{iA}\big)\right)}{\text{Var}\left(\Delta_i\right)} \label{eq:rho_reverse}
\end{equation}

\item The best linear predictor (BLP) of the true value $\Delta_i$ given $\hDelta_{iA}$ is given by
\begin{equation}
\text{BLP}\big(\hDelta_{iA}\big)=\mu+\rho_A\left(\hDelta_{iA}^d-\mu\right)
\end{equation}

\item The BLP of $\Delta_i$ given both the empirical estimate $\hat{\Delta}_i$ and the auxiliary forecast $\hat{\Delta}_{iA}$ is given by: 
\begin{equation}
\text{BLP}\left(\hat{\Delta}_i, \hat{\Delta}_{iA}\right) = \mu + \frac{\sigma^2(1-\rho_A)(\hDelta_i-\mu)+\tau_i^2\rho_A(\hDelta_{iA}^d-\mu)}{\tau_i^2+\sigma^2(1-\rho_A)}
\end{equation}
\end{enumerate}
\end{proposition}

Part 1 of Proposition \ref{prop:forecast_info} follows from the well-known property that in a univariate regression, the $R^2$ is the square of the correlation of the two variables. We restate this property because it is helpful for some of the identification and bounding arguments we pursue below. Part 1 of Proposition \ref{prop:forecast_info} also highlights that we can alternatively regard forecast information as the fraction of the variation in true values that the best linear predictor can explain. Restricting attention to linear predictive relationships may seem limiting, but in Section \ref{sec:model_robustness} we show that, with limited information about the joint distribution of $\big(\Delta_i,\hDelta_{iA}\big)$, $\rho_A$ measures the best possible guarantee of how much of the variation of $\Delta_i$ can be explained by $\hDelta_{iA}$.

Part 2 of Proposition \ref{prop:forecast_info} shows that forecast information characterizes the optimal use of the forecasts on their own. When estimating $\Delta_i$ given only the forecast $\hat{\Delta}_{iA}$, $\text{BLP}(\hDelta_{iA})$ places weight $\rho_A$ on the debiased forecast relative to the mean $\mu$. Under the assumptions of the model, $\text{BLP}(\hDelta_{iA})$ can be estimated as the fitted values from a regression of the empirical estimates $\hat{\Delta}_i$ on the forecasts $\hDelta_{iA}$.

Part 3 of Proposition \ref{prop:forecast_info} shows that forecast information also characterizes how much weight to put on the auxiliary forecast versus the empirical estimate when the two are combined to form the best linear prediction of the true effect. Both the empirical estimates and forecasts carry information about the true values, so the firm can generally do better by combining them than by using either alone \citep{bates_granger1969, clemen1989}. The relative weight on the debiased forecast versus the empirical estimate is proportional to $\rho_A/(1-\rho_A)$. When $\rho_A = 0$, the forecast contains no information and the BLP reduces to the standard shrinkage estimator $\text{BLP}(\hat{\Delta}_i, \hat{\Delta}_{iA}) = \rho_{iD} \hat{\Delta}_i + (1 - \rho_{iD}) \mu$, with $\rho_{iD} = \sigma^2 (\sigma^2 + \tau_i^2)^{-1}$. When $\tau_i^2 \rightarrow \infty$ (the special case of no empirical data), the BLP reduces to the forecast-only BLP introduced in part 2 of the proposition.

Applying the idea of forecast information to the empirical estimates provides additional intuition for the measure. The empirical estimates can be thought of as forecasts with no bias $(\alpha_0, \alpha_1) = (0,1)$ and noise $\bar{\tau}^2 = E(\tau_i^2)$. Evaluating equation (\ref{eq:rho}) at these values yields the signal-to-noise ratio $\rho_D = \sigma^2/ \text{Var}(\hat{\Delta}_i) = \sigma^2/(\sigma^2 + \bar{\tau}^2)$. The quantities $\rho_A$ and $\rho_D$ therefore measure the informativeness of the forecasts and empirical data, respectively, on a common scale.

\begin{comment}
\begin{proposition}[\textbf{Combining empirical estimates and auxiliary forecasts}]\label{prop:combined_blp}
Under equations (\ref{eq:prior}) through (\ref{eq:independence}), the BLP of $\Delta_i$ given both the empirical estimate $\hat{\Delta}_i$ and the auxiliary forecast $\hat{\Delta}_{iA}$ is given by: 
\begin{equation}
\text{BLP}\left(\hat{\Delta}_i, \hat{\Delta}_{iA}\right) = \mu + \lambda_i \left( \frac{\hat{\Delta}_i - \mu}{\tau_i^2}  + \frac{\hat{\Delta}_{iA}^d  - \mu}{\big(\sigma_A^d\big)^2}\right)
\end{equation}
\noindent where $\lambda_i = (1/\sigma^2 + 1/\tau_i^2 + 1/(\sigma_A^d)^2)^{-1}$.
\end{proposition}

Proposition \ref{prop:combined_blp} shows that $\text{BLP}(\hat{\Delta}_i, \hat{\Delta}_{iA})$ combines the empirical estimate and debiased forecast according to their relative precision, treating the forecast as an additional noisy signal regarding the true value. When $\rho_A = 0$, the forecast contains no information and the BLP reduces to the standard shrinkage estimator $\text{BLP}(\hat{\Delta}_i, \hat{\Delta}_{iA}) = \rho_{iD} \hat{\Delta}_i + (1 - \rho_{iD}) \mu$, with $\rho_{iD} = \sigma^2 (\sigma^2 + \tau_i^2)^{-1}$ the change-specific analogue of $\rho_D$. When $\tau_i^2 \rightarrow \infty$ (the special case of no empirical data), the BLP reduces to the forecast-only BLP introduced in part 2 of Proposition \ref{prop:forecast_info}.
\end{comment}

\subsection{The Value of Auxiliary Forecasts in Prediction and Product Launch Decisions}

Building on Proposition \ref{prop:forecast_info}, the next set of results shows that $\rho_A$ is a sufficient statistic for the value of auxiliary forecasts in prediction and decision tasks.  For a given task with fixed parameters $\mu$ and $\sigma^2$, we say that $\rho_A$ is a \emph{sufficient statistic} for the auxiliary forecast content if conditional on $\rho_A$, knowing the parameters $\alpha_0$, $\alpha_1$, and $\sigma_A^2$ does not alter the conclusion.

Forecast information completely characterizes the point-estimation benefits of the auxiliary forecasts. Let $\text{MSE}(\cdot)$ denote the mean squared error of the BLP of $\Delta_i$ given the arguments. Proposition \ref{prop:mse_value} characterizes the MSE of $\text{BLP}(\hat{\Delta}_i, \hat{\Delta}_{iA})$ and shows that it depends on the forecast only through forecast information $\rho_A$. Intuitively, forecast information is the $R^2$ of a univariate regression of true values on the forecast alone. Because the forecast and the A/B test estimate are conditionally independent given the true value, forecast information determines the forecast's partial $R^2$ when added to a regression that already includes the A/B test estimate. As a result, holding the A/B test precision and value distribution fixed, forecast information alone determines how much the forecast reduces the MSE of the combined BLP.

\vspace{0.5pc}

\begin{proposition}[\textbf{The value of auxiliary forecasts in point estimation}]\label{prop:mse_value}
Consider the MSE of the BLP of $\Delta_i$ formed from $\hat{\Delta}_i$ and $\hat{\Delta}_{iA}$, $\text{MSE}(\hat{\Delta}_i, \hat{\Delta}_{iA})$. Under equations (\ref{eq:prior}) through (\ref{eq:independence}), $\rho_A$ is a sufficient statistic for the forecast content in forming $\text{MSE}(\hat{\Delta}_i, \hat{\Delta}_{iA})$, and $\text{MSE}(\hat{\Delta}_i, \hat{\Delta}_{iA})$ is strictly decreasing in $\rho_A$ when $\sigma^2 > 0$ and $\tau_i^2 > 0$. In particular,
\begin{equation}
    \text{MSE}\left(\hat{\Delta}_i, \hat{\Delta}_{iA}\right) = \frac{\sigma^2 \left(1 - \rho_A\right) \tau_i^2}{\sigma^2\left(1 - \rho_A\right) + \tau_i^2} \label{eq:mse_both}
\end{equation}
The proportional reduction in MSE from adding the forecast to the empirical estimate is:
\begin{equation}
    \frac{\text{MSE}\left(\hat{\Delta}_i\right) - \text{MSE}\left(\hat{\Delta}_i, \hat{\Delta}_{iA}\right)}{\text{MSE}\left(\hat{\Delta}_i\right)} = \frac{\rho_A \cdot \tau_i^2}{\sigma^2\left(1 - \rho_A\right) + \tau_i^2} \label{eq:marginal_value}
\end{equation}
\end{proposition}

Equation (\ref{eq:mse_both}) shows that the forecasts improve point estimation by reducing the variance of true values from $\sigma^2$ to the effective variance $\sigma^2(1 - \rho_A)$. More informative forecasts shrink this effective variance further, so the MSE is decreasing in $\rho_A$ and the proportional reduction in MSE is increasing in $\rho_A$. The baseline MSE without the forecast is $\text{MSE}(\hat{\Delta}_i) = \sigma^2 \tau_i^2 / (\sigma^2 + \tau_i^2)$. When $\tau_i^2 \to 0$ (the special case where the empirical estimate is infinitely precise), the marginal benefit of the forecast vanishes. When $\tau_i^2 \to \infty$ (the special case of no empirical data), the forecast alone reduces MSE by a fraction $\rho_A$ relative to predicting the mean $\mu$. 

Equation (\ref{eq:mse_both}) also has a natural sample-size interpretation. Consider the standard case where an empirical estimate based on $n_i$ observations has sampling variance proportional to $1/n_i$, and recall that $\rho_{iD}=\sigma^2(\sigma^2+\tau_i^2)^{-1}$ measures the information in the estimate. The forecast contributes the same information as increasing the empirical sample size from $n_i$ observations to $n_i + n_{iA}$ observations, where $n_{iA}$ is the forecast's equivalent additional sample size defined by: 

\begin{equation}
   n_{iA}
    = n_i \left(
    \frac{\rho_A/(1-\rho_A)}
    {\rho_{iD}/(1-\rho_{iD})}\right)
    \label{eq:forecast_equivalent_sample_size}
\end{equation}

Combining the forecast with an empirical estimate based on $n_i$ observations therefore achieves the same MSE as using an empirical estimate based on $n_i + n_{iA}$ observations without the forecast. For example, when $\rho_A=\rho_{iD}$, the forecast doubles the effective empirical sample size. 

Proposition \ref{prop:mse_value} therefore suggests two ways the firm can leverage the combination of its empirical estimates and forecasts. First, holding the empirical sample size fixed, the firm can use the forecast to reduce MSE, as characterized by equation (\ref{eq:marginal_value}). Second, holding MSE fixed, the firm can use the forecast to reduce the empirical sample size it must acquire, as characterized by equation (\ref{eq:forecast_equivalent_sample_size}). 

Under additional distributional assumptions, forecast information also completely characterizes the decision-making benefits of the auxiliary forecasts. Consider a firm that launches a product change when the BLP of the change's value exceeds a threshold $c_i$, leaving it with net value $(\Delta_i - c_i)$. Under the assumption that the true values and forecasts are jointly normally distributed --- an assumption maintained in work evaluating agentic AI forecasts \citep{ashokkumar2026, hut2026, schultzberg2026} --- the BLP equals the posterior mean, making this launch decision rule Bayes optimal \citep{azevedo2020}. Proposition \ref{prop:launch_value} shows that, given this launch decision rule, the expected net value of launches when incorporating the forecasts depends on the forecasts only through forecast information $\rho_A$ and is strictly increasing in $\rho_A$. 

\vspace{0.5pc}

\begin{proposition}[\textbf{The value of auxiliary forecasts in decision making}]\label{prop:launch_value}
Consider a firm that launches product change $i$ if and only if $\text{BLP}(\hat{\Delta}_i, \hat{\Delta}_{iA})$ exceeds a threshold $c_i$, capturing net value $\Delta_i - c_i$ per launch, and let $V_i$ denote the expected net value from the launch decision. Under equations (\ref{eq:prior}) through (\ref{eq:independence}) and the additional assumption that $\hat{\Delta}_{iA}$ and $\Delta_i$ are jointly normal, $\rho_A$ is a sufficient statistic for the forecast content when determining $V_i$, and $V_i$ is strictly increasing in $\rho_A$ when $\sigma^2 > 0$ and $\tau_i^2 > 0$. In particular,
\begin{equation}
    V_i = \left(\mu - c_i\right) \Phi\left(\frac{\mu - c_i}{\tilde{\sigma}_i}\right) + \tilde{\sigma}_i \phi\left(\frac{\mu - c_i}{\tilde{\sigma}_i}\right)
\end{equation}
where:
\begin{equation}
    \tilde{\sigma}_i^2 = \frac{\sigma^2 \left(\sigma^2\left(1 - \rho_A\right) + \rho_A \tau_i^2\right)}{\sigma^2\left(1 - \rho_A\right) + \tau_i^2}
\end{equation}
\end{proposition}

\begin{comment}
Assume the conditions of Proposition \ref{prop:mse_value}, with $\big(\Delta_i,\hDelta_{iA}\big)$ jointly normally distributed. Consider a firm that launches product change $i$ if and only if its BLP estimate exceeds a threshold $c_i$, capturing net value $\Delta_i - c_i$ per launch. If sampling variance is proportional to $1/n_i$, then adding the forecast to an experiment of size $n_i$ yields the same improvement in decision value, in expectation, as increasing its sample size to $n_i+n_{iA}$, where $n_{iA}$ is defined in \eqref{eq:forecast_equivalent_sample_size}.
\end{comment}

The variance of $\text{BLP}(\hat{\Delta}_i, \hat{\Delta}_{iA})$ is given by $\tilde{\sigma}_i^2 = \sigma^2 - \text{MSE}(\hat{\Delta}_i, \hat{\Delta}_{iA})$. It captures the variation in the true values that the firm is able to resolve after observing both the empirical estimate and the forecast. As forecast information increases, estimation error falls and the BLP becomes more dispersed, more closely tracking the true heterogeneity in the value of changes. This sharper separation of high- and low-value changes increases the expected value of launches. 

Taken together, Propositions \ref{prop:mse_value} and \ref{prop:launch_value} establish forecast information as a key quantity governing the value of auxiliary forecasts. Under the given assumptions, it alone determines both their point-estimation and decision-making benefits, making it a natural target when evaluating and comparing forecasts. 

\subsection{Robustness to Distributional Assumptions}
\label{sec:model_robustness}

In Proposition \ref{prop:decision_value}, we generalize the ranking implied by Proposition \ref{prop:launch_value} to arbitrary decisions, without assuming that $\Delta_i$ is normally distributed. To compare forecasting methods $m\in\{1,2\}$, let $\hat{\Delta}_{iA}^{m} = \alpha_{0m} + \alpha_{1m}\Delta_i + u_{iA}^{m}$ denote method $m$'s forecast, as in equation (\ref{eq:forecast_mc_1}), with $\alpha_{1m}\neq 0$ and forecast information $\rho_{Am}$. 

We impose three conditions on the forecast errors $u_{iA}^{m}$. First, each error is independent of $\Delta_i$. Second, both errors belong to a common scale family: $u_{iA}^{m}\sim F_{\sigma_{Am}}$ for $\mathcal{F}=\{F_s:s\geq 0\}$, a set of symmetric, mean-zero distributions of the same shape that differ only in scale. $F_0$ puts all its mass at zero, and $\varepsilon\sim F_s$ implies $b\varepsilon\sim F_{bs}$ for every $b\geq 0$. Third, the family has an added-noise property: a larger-scale error can always be generated from a smaller-scale one by adding independent mean-zero noise. Formally, whenever $0\leq s\leq t$ and $\varepsilon_s\sim F_s$, there exists a mean-zero error $\eta_{s,t}$, independent of $\varepsilon_s$, such that $\varepsilon_s+\eta_{s,t}\sim F_t$. Gaussian and Laplace scale families both have this property \citep{dytso2018}.

Under these three conditions, we obtain the following result:

\vspace{0.5pc}

\begin{proposition}[\textbf{The ranking of auxiliary forecasts in general decision problems}]
\label{prop:decision_value}
Suppose that $\sigma^2>0$ and that two auxiliary forecasting methods satisfy the preceding conditions, with $\rho_{A1}\geq\rho_{A2}>0$. Consider any Borel action set $\mathcal{A}\subseteq\mathbb{R}^k$, which may be discrete or continuous, and any jointly measurable payoff function $\pi(a,\Delta_i)$. Assume that the relevant conditional expectations are well defined, that the maxima below are attained by measurable choices, and that the resulting optimal payoffs have finite expectations. Then
\begin{equation}
E\left[
\max_{a\in\mathcal{A}}
E\left[\pi(a,\Delta_i)\mid\hat{\Delta}_{iA}^{1}\right]
\right]
\geq
E\left[
\max_{a\in\mathcal{A}}
E\left[\pi(a,\Delta_i)\mid\hat{\Delta}_{iA}^{2}\right]
\right].
\label{eq:decision_value_forecast_only}
\end{equation}
The same ranking holds when each forecast is combined with the same empirical estimate:
\begin{equation}
E\left[
\max_{a\in\mathcal{A}}
E\left[\pi(a,\Delta_i)\mid\hat{\Delta}_i,\hat{\Delta}_{iA}^{1}\right]
\right]
\geq
E\left[
\max_{a\in\mathcal{A}}
E\left[\pi(a,\Delta_i)\mid\hat{\Delta}_i,\hat{\Delta}_{iA}^{2}\right]
\right].
\label{eq:decision_value_combined}
\end{equation}
If $\rho_{A1}=\rho_{A2}$, both inequalities hold with equality for every such $\mathcal{A}$ and $\pi$.
\end{proposition}

Proposition \ref{prop:decision_value} trades an exact value formula for a more general ranking. It holds for arbitrary decisions without assuming that true product values or forecast errors are normally distributed. Two special cases recover, in ranking form only, results we have already established. Setting $\mathcal{A}=\{0,1\}$ and $\pi(a,\Delta_i)=a(\Delta_i-c_i)$ recovers the launch problem, so Proposition \ref{prop:decision_value} implies the ranking underlying Proposition \ref{prop:launch_value}'s exact value formula. Setting $\mathcal{A}=\mathbb{R}$ and $\pi(a,\Delta_i)=-(a-\Delta_i)^2$ corresponds to point prediction under squared-error loss, where the optimal action is the conditional mean. Proposition \ref{prop:decision_value} then implies the ranking underlying Proposition \ref{prop:mse_value}'s exact MSE formula: higher forecast information weakly lowers the MSE of the optimal predictor, whether the forecast is used alone or combined with the same empirical estimate.\footnote{The squared-error example ranks unrestricted optimal predictors, whereas Proposition \ref{prop:mse_value} gives the BLP's exact MSE under the baseline moment assumptions. The two predictors coincide under joint normality. Without normality, Proposition \ref{prop:mse_value} continues to give the BLP's exact MSE, while Proposition \ref{prop:decision_value} ranks potentially nonlinear optimal predictors under the stronger added-noise assumption.}

\begin{comment}
When the optimal action based on method 1's information is unique (almost surely), the corresponding inequality is strict exactly when that action cannot be determined from method 2's information. That is, when cases that look the same under method 2 can lead method 1 to choose different actions. For squared-error prediction, this means that method 1's additional information changes the conditional-mean prediction with positive probability.
\end{comment}

Proposition \ref{prop:robust_information} uses a standard minimax argument to justify the focus on linear predictors and our specific definition of forecast information. Suppose that only the first and second moments of the joint distribution of true values, empirical estimates, and forecasts are known (with reasonable confidence). Higher-order moments could in principle reveal more but are more difficult to estimate reliably, especially when signal-to-noise ratios are low \citep{demichele_debartolo2025}. We show that linear prediction rules are ``robustly optimal'' in the sense that no other predictor, linear or otherwise, can guarantee a lower worst-case MSE when the analyst cannot make assumptions about higher-order moments.

Formally, let $\mathcal{P}_{iA}$ denote the set of all joint distributions of $(\Delta_i,\hat{\Delta}_{iA})$ with the same joint mean vector and covariance matrix as those implied by equations (\ref{eq:prior}) and (\ref{eq:forecast_mc_1}). Fix a product change $i$ with $\tau_i^2<\infty$, and let $\mathcal{P}_i$ denote the set of all joint distributions of $(\Delta_i,\hat{\Delta}_i,\hat{\Delta}_{iA})$ with the same joint mean vector and covariance matrix as those implied by equations (\ref{eq:prior}) through (\ref{eq:independence}). Proposition \ref{prop:robust_information} shows that the BLPs characterized in Proposition \ref{prop:forecast_info} are robustly optimal over $\mathcal{P}_{iA}$ and $\mathcal{P}_i$, respectively. Our definition of forecast information, $\rho_A$, is the best guarantee one can obtain on the fraction of variance of the true values $\Delta_i$ that the forecasts $\hDelta_{iA}$ could explain.
\vspace{0.5pc}

\begin{proposition}[\textbf{Robust optimality of the BLP}]
\label{prop:robust_information}
Suppose that $\sigma^2>0$ and $\text{Var}(\hat{\Delta}_{iA})>0$. 
\begin{enumerate}
\item Among all measurable predictors $g(\hDelta_{iA})$,  $\text{BLP}(\hat{\Delta}_{iA})$ minimizes worst-case MSE over $\mathcal{P}_{iA}$:
\begin{align}
&\inf_g\sup_{P\in\mathcal{P}_{iA}}
E_P\left[\left(\Delta_i-g(\hat{\Delta}_{iA})\right)^2\right] \nonumber \\
&\qquad=\operatorname{MSE}(\hat{\Delta}_{iA})
=\sigma^2(1-\rho_A). \label{eq:rho_minimax_information}
\end{align}
The forecast-only BLP attains this minimax value under every distribution in $\mathcal{P}_{iA}$. Thus, $\rho_A$ is exactly the fraction of baseline MSE that this robustly optimal predictor eliminates. Equivalently, $\rho_A$ is the best guarantee for the fraction of variation of $\Delta_i$ that can be explained by $\hDelta_{iA}$
\begin{equation}
    \rho_A
    = \inf_{P\in\mathcal{P}_{iA}}
    \frac{\text{Var}_P\left(E_P\left(\Delta_i\mid\hat{\Delta}_{iA}\right)\right)}{\sigma^2}. \label{eq:rho_robust_information}
\end{equation}
A jointly normal distribution with the specified moments is least favorable for the minimax problem and attains the infimum in equation (\ref{eq:rho_robust_information}).

\item Among all measurable predictors $g(\hDelta_i,\hDelta_{iA})$, $\text{BLP}(\hDelta_i,\hat{\Delta}_{iA})$ minimizes worst-case MSE over $\mathcal{P}_i$:
\begin{align}
&\inf_g\sup_{P\in\mathcal{P}_i} E_P\left[\left(\Delta_i-g(\hat{\Delta}_i,\hat{\Delta}_{iA})\right)^2\right] \nonumber \\
&\qquad = \operatorname{MSE}(\hat{\Delta}_i,\hat{\Delta}_{iA})
=\frac{\sigma^2(1-\rho_A)\tau_i^2}{\sigma^2(1-\rho_A)+\tau_i^2}.
\end{align}
The combined BLP attains this minimax value under every distribution in $\mathcal{P}_i$. A jointly normal distribution with the specified moments is least favorable.
\end{enumerate}
\end{proposition}

%Proposition \ref{prop:robust_information} shows that, relative to predicting the mean $\mu$, $\text{BLP}(\hat{\Delta}_{iA})$ eliminates a fraction $\rho_A$ of the MSE under every distribution consistent with the first and second moments, and that no potentially nonlinear predictor can guarantee a larger reduction.

Equation (\ref{eq:rho_robust_information}) provides intuition for why forecast information takes the form of a squared correlation without requiring a linear conditional relationship. $\rho_A$ is the smallest fraction of true-value variation explained by the optimal, potentially nonlinear predictor across all distributions consistent with the first and second moments. A particular distribution may contain additional nonlinear predictive content, but this additional content cannot be guaranteed from the moments identified by our method-of-moments estimation. Equation (\ref{eq:rho_robust_information}) also generalizes Part 1 of Proposition \ref{prop:forecast_info}. Under joint normality, $\text{BLP}(\hDelta_{iA}) = E(\Delta_i \mid \hDelta_{iA})$, and equation (\ref{eq:rho_robust_information}) reduces to equation (\ref{eq:rho_reverse}).

\vspace{0.5pc}
\begin{comment}
\begin{proposition}[\textbf{Robust optimality of the combined BLP}]
\label{prop:minimax_blp}
Suppose that $\text{Var}((\hat{\Delta}_i,\hat{\Delta}_{iA})')$ is nonsingular. Among all measurable predictors $g:\mathbb{R}^2\rightarrow\mathbb{R}$, the BLP minimizes worst-case MSE over $\mathcal{P}_i$:
\begin{align}
&\inf_g\sup_{P\in\mathcal{P}_i} E_P\left[\left(\Delta_i-g(\hat{\Delta}_i,\hat{\Delta}_{iA})\right)^2\right] \nonumber \\
&\qquad = \operatorname{MSE}(\hat{\Delta}_i,\hat{\Delta}_{iA})
=\frac{\sigma^2(1-\rho_A)\tau_i^2}{\sigma^2(1-\rho_A)+\tau_i^2}.
\end{align}
The combined BLP attains this minimax value under every distribution in $\mathcal{P}_i$. A jointly normal distribution with the specified moments is least favorable.
\end{proposition}

Proposition \ref{prop:minimax_blp} shows that $\text{BLP}(\hat{\Delta}_i, \hat{\Delta}_{iA})$ achieves Proposition \ref{prop:mse_value}'s MSE under every distribution in $\mathcal{P}_i$, and that no potentially nonlinear predictor can guarantee a lower MSE.

Propositions \ref{prop:robust_information} and \ref{prop:minimax_blp} both condition on the population moments. Sampling uncertainty in their method-of-moments estimates remains a separate consideration.
\end{comment}

\section{Estimating Forecast Information}
\label{sec:estimation}
\subsection{Method of Moments}

We can estimate forecast information $\rho_A$ from a small set of population moments. Under equations (\ref{eq:prior}) through (\ref{eq:independence}), the model implies five population moment conditions that identify the five unknown parameters $(\mu, \sigma^2, \alpha_0, \alpha_1, \sigma_A^2)$: 

\vspace{-1pc}
\begin{align}
    E(\hat{\Delta}_i) &= \mu \label{eq:moment_1} \\
    E(\hat{\Delta}_{iA}) &= \alpha_0 + \alpha_1 \mu \label{eq:moment_2} \\
    \text{Var}(\hat{\Delta}_i) -  \frac{1}{N} \sum_{i=1}^N \tau_i^2 &= \sigma^2 \label{eq:moment_3} \\
    \text{Cov}(\hat{\Delta}_i, \hat{\Delta}_{iA}) &= \alpha_1 \sigma^2 \label{eq:moment_4} \\
    \text{Var}(\hat{\Delta}_{iA}) &= \alpha_1^2 \sigma^2 + \sigma_A^2 \label{eq:moment_5}
\end{align}

Combining equations (\ref{eq:moment_4}) and (\ref{eq:moment_5}), forecast information can be expressed entirely in terms of population second moments: 

\begin{equation}
    \rho_A = \frac{\text{Cov}(\hat{\Delta}_i, \hat{\Delta}_{iA})^2}{\sigma^2 \cdot \text{Var}(\hat{\Delta}_{iA})} \label{eq:rho_moments}
\end{equation} 

Our estimator replaces each population moment with its sample analogue:

\begin{equation}
    \hat{\rho}_A = \frac{\widehat{\text{Cov}}(\hat{\Delta}_i, \hat{\Delta}_{iA})^2}{\hat{\sigma}^2 \cdot \widehat{\text{Var}}(\hat{\Delta}_{iA})} \label{eq:rho_estimator}
\end{equation}

\noindent where $\hat{\sigma}^2 = \max(\widehat{\text{Var}}(\hat{\Delta}_i) - \frac{1}{N} \sum_{i=1}^N \tau_i^2, 0)$.

Under standard regularity conditions, $\hat{\rho}_A$ is consistent for $\rho_A$ \citep{newey1994}. Sampling uncertainty in $\hat{\rho}_A$ can be quantified via bootstrap methods that either reweight or resample the triples $(\hat{\Delta}_i, \tau_i^2, \hat{\Delta}_{iA})$. 

Applying $(\hat\alpha_0, \hat\alpha_1, \hat\rho_A)$ to debias and weight forecasts for new product changes requires that $(\alpha_0, \alpha_1, \sigma_A^2, \sigma^2)$ be stable between the historical sample used for estimation and the new changes being forecast. This assumption may be violated if the forecasting method or its in-context examples are updated between estimation and application, or if the new changes differ systematically from the historical sample (e.g., a different product domain or time period).

\subsection{Diagnostics}
\label{sec:diagnostics}

The correlation between the empirical estimates and the forecasts provides a diagnostic for forecast information. Recall from section \ref{sec:model_information} that $\rho_D = \sigma^2/\text{Var}(\hDelta_i)$ is forecast information applied to the empirical estimates. Substituting equations (\ref{eq:moment_4}) and (\ref{eq:moment_5}) into the definition of $\rho_A$, forecast information can be written as:

\begin{equation}
    \rho_A = \frac{\text{Cov}(\hDelta_i, \hDelta_{iA})^2}{ \text{Var}(\hDelta_i) \cdot \text{Var}(\hDelta_{iA})} \cdot\frac{1}{\rho_D}=\frac{\text{Corr}(\hDelta_i,\hDelta_{iA})^2 }{\rho_D}\label{eq:rho_correlation}
\end{equation}

\noindent Equation \eqref{eq:rho_correlation} provides a theoretical foundation for measurement-error-adjusted correlations derived under joint normality, including the accuracy benchmark in \citet{ashokkumar2026} and the trial-level surrogacy measure in \citet{schultzberg2026}, neither of which is shown to be sufficient for a formal estimation or decision problem. Propositions \ref{prop:mse_value} and \ref{prop:launch_value} show that forecast information is. Moreover, because $\rho_D\leq 1$, an immediate corollary is that:

\begin{equation}
    \rho_A \geq \text{Corr}(\hDelta_i,\hDelta_{iA})^2 \label{eq:rho_correlation_bound}
\end{equation}

The squared correlation between the forecasts and empirical estimates provides a lower bound for forecast information, with the gap between the lower bound and actual forecast information determined by the signal-to-noise ratio $\rho_D$. The noisier the empirical estimates, the more forecast information a given correlation implies.

This diagnostic is particularly useful when forecasts are available for only a small sample but the signal-to-noise ratio of the empirical estimates $\rho_D$ can be estimated based on a larger historical empirical analysis. Similar to forecast information, $\rho_D$ can be estimated based on historical analyses, leveraging the population moment condition in equation \eqref{eq:moment_3}. In many empirical Bayes applications \citep{azevedo2019}, the parameters needed to compute $\rho_D$ are already estimated to determine optimal shrinkage. These estimates can be combined with the estimated correlation between the empirical estimates and forecasts to estimate forecast information, even when the forecasts are available for only a relatively small sample.\footnote{Such a two-sample approach would require the assumption that the smaller and larger samples are drawn from the same data generating process.} 

More generally, the decomposition in equation (\ref{eq:rho_correlation}) provides a simple way to assess how assumptions regarding the signal-to-noise ratio of the empirical estimates translate into forecast information.

\section{Empirical Application: A/B Testing Product Changes at Amazon}
\label{sec:empirical}

We illustrate our framework using forecasts of the impacts of product changes tested via A/B tests at Amazon. We generate agentic AI forecasts of the impact of each product change via off-the-shelf LLMs, varying both model capability and the information to which the models have access. We estimate the information content of the forecasts using the A/B test estimates as the corresponding empirical estimates. Due to confidentiality constraints, we report results in relative terms and abstract away from details regarding the business context. 

\subsection{Product Change Data}

We obtain data on a sample of 1,898 product changes on the Amazon retail website that were tested via 1,383 A/B tests between January and August 2026.\footnote{Some A/B tests include multiple product changes simultaneously via multiple treatment arms.} The product changes are diverse, ranging from small user-interface adjustments, such as the placement or style of a promotional image, to substantial changes in underlying systems, such as revisions to a content ranking model.

For each product change, we observe an A/B test estimate of the percent impact on a primary revenue metric $\hat{\Delta}_i$ and its sampling variance $\tau_i^2$. The revenue metric is well suited for our analysis for two reasons. First, the pathways through which the product changes may impact the metric are often relatively direct, giving an LLM a basis for reasoning about the impacts of the changes. Second, it has a relatively high signal-to-noise ratio, enabling us to more easily separate the quality of the forecasts from noise in the A/B test estimates.

We also observe a text description of each product change. The descriptions are recorded before the A/B tests are run and therefore do not reference the results from the A/B tests. The descriptions typically include details about what is changing, as well as motivation for the change. The descriptions vary in detail and length, introducing variation in description quality that we explore in our analysis. 

\subsection{Constructing Forecasts of Impacts}

For each product change, we construct agentic AI forecasts of its impact via off-the-shelf LLMs, varying both model capability and the information to which the models have access. We consider two off-the-shelf LLMs, which we label the ``lower-capability model'' and the ``higher-capability model'' because the latter has higher reasoning depth and a higher per-token cost. For each model, we construct forecasts without in-context examples, where the model is provided only text descriptions of the product changes. We also construct forecasts with in-context examples, where the model is additionally given the text description and realized A/B test estimates for a separate sample of 100 other product changes. In all cases, we include in the prompting of the model general business context, such as background on potential mechanisms through which changes can impact the revenue metric.  

For each product change and model-by-example combination, we obtain five independent forecasts and the model's corresponding reasoning. We define $\hat{\Delta}_{iA}$ to be the average of the forecasts across replications, reducing variance driven by the model's stochastic output. In Table \ref{tab:single_replicate}, we report our main results using a single replicate instead. Because the forecast for each product change is constructed without any access to that change's own A/B test data, the conditional independence assumption in equation (\ref{eq:independence}) is likely satisfied. Consistent with this, we find no evidence in the model reasoning of a forecast referring to its own test's results.

We additionally use the lower-capability model to classify each product change's description as low, medium, or high quality, based on whether the description contains enough information to reason about the change's likely impact. We use this same classification for every model-by-example combination, so the analysis sample does not vary across specifications. 

\subsection{Analysis Sample and Summary Statistics}

We construct our analysis sample in two steps. First, we exclude product changes used to build our in-context examples. These 100 product changes correspond to 98 distinct A/B tests. Because several of these tests have multiple treatment arms, removing every product change associated with them removes 190 product changes in total, leaving 1,708. Second, we exclude the 165 product changes with low-quality descriptions, leaving a final analysis sample of 1,543 product changes and 1,155 A/B tests. In Table \ref{tab:model_training_incl_low_quality}, we report our main results without this description quality restriction. 

Table \ref{tab:summary_stats} presents summary statistics for the sample. Both the A/B test estimates and forecasts are centered close to zero, with standard deviations ranging from 0.16 to 0.65 percent. The share of product changes for which the forecast is precisely zero varies across model-by-example combinations, from 1.1 percent for the higher-capability model with examples to 49.1 percent for the lower-capability model without examples. The large prevalence of exact zeros for the lower-capability model without examples suggests frequent rounding.

\begin{table}[h!]
    \centering
    \caption{Summary statistics for the A/B test estimates and agentic AI forecasts}
    \label{tab:summary_stats}
    {\footnotesize
    \begin{tabular}{llcccccc}
    \toprule
    \multicolumn{8}{c}{\emph{Panel A: A/B test estimates}} \\
    \midrule
     & & $N$ & Mean & Std. deviation & Percent $= 0$ & Min & Max \\
     &  & 1{,}543 & $-0.00$\% & 0.65\% & 0.0\% & $-8.80$\% & 14.29\% \\
    \midrule
    \multicolumn{8}{c}{\emph{Panel B: Agentic forecasts}} \\
    \midrule
    Model & Examples & $N$ & Mean & Std. deviation & Percent $= 0$ & Min & Max \\
    Lower-capability model & No Examples & 1{,}543 & $-0.02$\% & 0.49\% & 49.1\% & $-7.00$\% & 5.80\% \\
    Lower-capability model & With Examples & 1{,}543 & 0.01\% & 0.16\% & 8.4\% & $-1.44$\% & 3.20\% \\
    Higher-capability model & No Examples & 1{,}543 & $-0.02$\% & 0.41\% & 11.9\% & $-4.00$\% & 9.00\% \\
    Higher-capability model & With Examples & 1{,}543 & $-0.00$\% & 0.30\% & 1.1\% & $-1.60$\% & 7.30\% \\
    \bottomrule
\end{tabular}

    }
    \vspace{-0.25pc}
    {\flushleft \scriptsize
    \begin{spacing}{0.95}
        Notes: This table presents summary statistics for the A/B test estimates (Panel A) and agentic AI forecasts (Panel B). ``Percent $ = 0$'' is the fraction of values that are exactly zero.
    \end{spacing}}
\end{table}

\subsection{Estimation}
\label{sec:empirical_estimation}

For each model-by-example combination, we estimate forecast information via the plug-in estimator in equation (\ref{eq:rho_correlation}), with $(\mu, \sigma^2)$ estimated by the method of moments. In Table \ref{tab:model_training_mle}, we report our main results with $(\mu, \sigma^2)$ instead estimated via maximum likelihood under the assumption that $G$ is the normal distribution. 

Following \citet{andrews_moon_shapiro2026}, we quantify sampling uncertainty in our estimates of forecast information via a Bayesian bootstrap with 2,000 replicates, allowing for dependence across treatments within a given test. We report 95 percent confidence intervals based on the 2.5th and 97.5th percentiles of the resulting bootstrap distribution.

\subsection{Results}
\label{sec:results}

\begin{figure}[h!]
    \centering
    \caption{Binned scatter plot of agentic forecasts against A/B test estimates by model and example condition}
    \label{fig:binscatter}
    \includegraphics[width=0.6\textwidth]{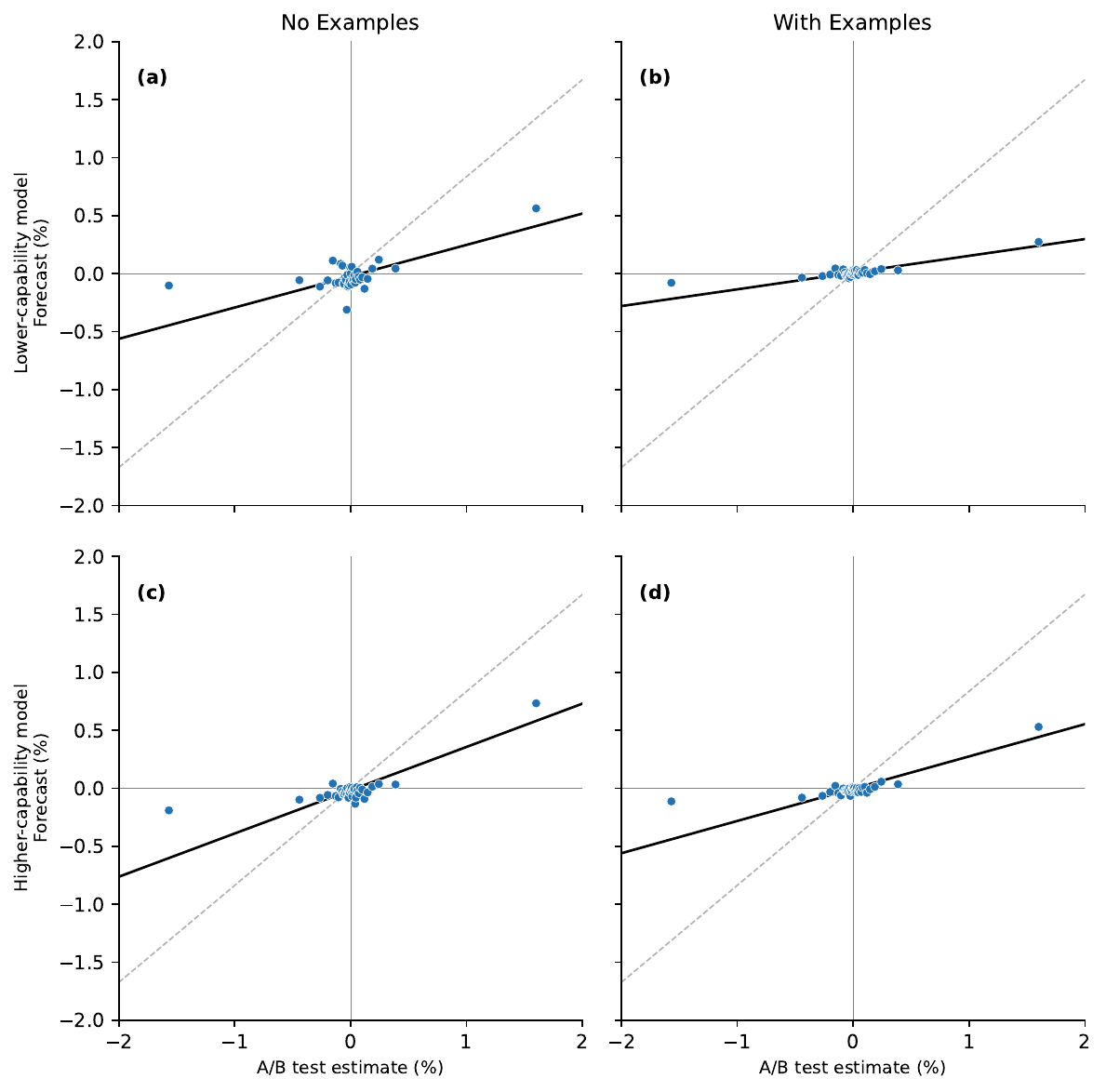}
    \vspace{-0.25pc}
    {\flushleft \scriptsize
    \begin{spacing}{0.95}
        Notes: This figure presents binscatters of the agentic forecasts against the A/B test estimates separately by model and example condition. Rows index model capabilities, while columns index example conditions. In each panel, product changes are sorted into 40 equal-sized bins by their A/B test estimate $\hat{\Delta}_i$. Each point plots the mean agentic forecast $\hat{\Delta}_{iA}$ (in percent) against the mean A/B test estimate (in percent) within a bin. The dashed line has slope $\hat{\rho}_D$, representing the benchmark if the forecasts perfectly revealed the true impact of each product change. The solid line shows the fitted regression line.
    \end{spacing}}
\end{figure}

The forecasts contain information about the true impacts of the product changes. Figure \ref{fig:binscatter} presents the reduced-form relationship between the forecasts ($y$-axis) and A/B test estimates ($x$-axis). Each panel plots the average forecast among quantile bins of the A/B test estimates. The dashed line has slope $\hat{\rho}_D$, which corresponds to the benchmark in which the forecasts are an unbiased estimate of the true effects. The solid line shows the fitted regression line. 

Figure \ref{fig:binscatter} shows that each of the four forecasts is positively associated with the A/B test estimates. However, this relationship is markedly shallower than the unbiased estimate in the dashed line, implying that AI-generated forecasts are not unbiased estimates of the true effects. Rather, AI-generated forecasts exhibit an attenuation bias, corresponding to $\alpha_1<1$ in the linear projection of equation \eqref{eq:forecast_mc_1}.

Table \ref{tab:model_training} translates these reduced-form relationships into estimates of forecast information. Panel A presents estimates of the correlation between the forecasts and A/B test estimates. Panel B translates these estimated correlations to $\hat{\rho}_A$ via equation \eqref{eq:rho_correlation} by combining them with the estimated signal-to-noise ratio of the A/B test estimates $\hat{\rho}_D$.

Table \ref{tab:model_training} shows that higher model capability and in-context examples both increase forecast information, though they are largely substitutes rather than complements. Adding in-context examples increases the lower-capability model's forecast information from 0.15 to 0.38, but only increases the higher-capability model's from 0.41 to 0.43. As a result, the performance gap between the two models without examples largely disappears once both are given examples. The fact that a small set of in-context examples can close most of the gap between model capabilities suggests that the higher-capability model draws on context --- perhaps from publicly available studies --- that resembles the kind of information contained in those examples. Consistent with this, forecast reasoning cites a specific historical product change in 6.0 to 8.1 percent of forecasts with examples, versus essentially 0 percent for forecasts without (see Figure \ref{fig:reasoning_citation}), indicating models draw on the in-context examples themselves rather than reasoning generically.

\begin{table}[h!]
    \centering
    \caption{Forecast information by model and example condition}
    \label{tab:model_training}
    {\footnotesize
    \begin{tabular}{lccc}
    \toprule
    \multicolumn{4}{c}{\emph{Panel A: Correlation Corr$(\hat{\Delta}_i, \hat{\Delta}_{iA})$}} \\
    \midrule
     & No Examples & With Examples & Difference \\
    \cmidrule(lr){2-3}
    Lower-capability model & 0.36 & 0.57 & 0.21 \\
     & [0.09, 0.63] & [0.18, 0.83] & [0.07, 0.28] \\[4pt]
    Higher-capability model & 0.59 & 0.60 & 0.01 \\
     & [0.20, 0.83] & [0.18, 0.85] & [$-0.08$, 0.08] \\[4pt]
    \cmidrule{1-4}
    Difference & 0.23 & 0.04 & $-0.19$ \\
     & [0.09, 0.30] & [$-0.04$, 0.08] & [$-0.28$, $-0.08$] \\
    \midrule
    \multicolumn{4}{c}{\emph{Panel B: Forecast information $\hat{\rho}_A$}} \\
    \midrule
     & No Examples & With Examples & Difference \\
    \cmidrule(lr){2-3}
    Lower-capability model & 0.15 & 0.38 & 0.23 \\
     & [0.01, 0.43] & [0.05, 0.73] & [0.03, 0.36] \\[4pt]
    Higher-capability model & 0.41 & 0.43 & 0.02 \\
     & [0.06, 0.74] & [0.05, 0.77] & [$-0.08$, 0.11] \\[4pt]
    \cmidrule{1-4}
    Difference & 0.26 & 0.05 & $-0.21$ \\
     & [0.05, 0.38] & [$-0.03$, 0.11] & [$-0.34$, $-0.04$] \\
    \bottomrule
\end{tabular}

    }
    \vspace{0.1pc}
    {\flushleft \scriptsize
    \begin{spacing}{0.95}
        Notes: This table presents estimates of forecast information separately by model and example condition. Panel A reports estimates of the correlation between the A/B test estimate and the agentic forecast. Panel B reports estimates of forecast information. 95 percent confidence intervals in brackets are based on a Bayesian bootstrap with 2{,}000 replicates.
    \end{spacing}}
\end{table}

The results are not driven by the AI model simply substituting some other product change's A/B test result for its forecast. The forecasts are based on the text description of the product change being evaluated. We show this by randomly permuting the text descriptions across product changes and estimating forecast information on this ``mismatched'' data set. Table \ref{tab:placebo_comparison} presents results from this placebo test. The resulting estimates of forecast information are statistically indistinguishable from zero for every model-by-example combination.

The information content in the forecasts is highly concentrated among large-impact changes. In Table \ref{tab:correlation_concentration}, we show that, across all four model-by-example combinations, the top 5 percent of product changes in terms of the A/B-test-only BLP account for 97-98 percent of the estimated correlation between the forecasts and A/B test estimates, making the precise magnitude of forecast information difficult to estimate, as reflected in the wide confidence intervals in Table \ref{tab:model_training}. This concentration is driven largely by the distribution of true impacts: the same 5 percent of product changes account for 90 percent of the estimated variance in true impacts. This suggests that outside the tails, there is very little systematic variation that \emph{any} forecast can explain.\footnote{Consistent with this, Table \ref{tab:spearman} shows that Spearman rank correlations --- which by design are less sensitive to tail behavior --- range from 0.05 to 0.10 --- meaningfully lower than the Pearson correlations. Still, three of the four model-by-example combinations remain statistically significant. Only the higher-capability model without examples has a bootstrap confidence interval that includes zero ($\hat{\rho}=0.055$, 95 percent CI $[-0.01, 0.12]$).}

The fact that forecast information is largely derived from product changes with large positive or negative effects makes the agentic AI forecasts well aligned with the economic objectives motivating the use of these forecasts. Under squared-error loss and value-based launch decisions, most of the gains from better estimation come from better estimating the product changes with large positive or negative effects. Correctly forecasting whether a near-zero effect size is positive or negative creates little economic and business value. 

Table \ref{tab:value} shows that the estimates of forecast information translate into better measurement and decision making. For decision making, we assume the firm launches product change $i$ if and only if $\text{BLP}(\hat{\Delta}_i, \hat{\Delta}_{iA})$ exceeds a threshold $c$, with $c$ calibrated so the firm launches 20 percent of changes. Table \ref{tab:value_appendix} shows the decision-value results are robust to this choice, reporting the same exercise at launch rates of 10 and 30 percent. Incorporating the forecasts reduces the MSE of the BLP of the impacts of product changes by 5.8 to 19.5 percent, equivalent to a sample size increase of 9.5 to 38.4 percent, and increases the expected net value of launch decisions by 0.6 to 2.0 percent, equivalent to a sample size increase of 8.7 to 37.1 percent, across the four model-by-example combinations.

\begin{table}[h!]
    \centering
    \caption{Value of the forecasts in point estimation and decision making}
    \label{tab:value}
    {\footnotesize
    \begin{tabular}{llcccc}
    \toprule
    & & \multicolumn{2}{c}{Panel A: Point estimation (MSE)} & \multicolumn{2}{c}{Panel B: Decision making} \\
    \cmidrule(lr){3-4}\cmidrule(lr){5-6}
    Model & Examples & Change from & Equivalent sample & Change from & Equivalent sample \\
    & & forecast & size increase & forecast & size increase \\
    \midrule
    Lower-capability model & No Examples & $-5.8$\% & 9.5\% & $+0.56$\% & 8.7\% \\
    Lower-capability model & With Examples & $-16.6$\% & 31.4\% & $+1.70$\% & 30.2\% \\
    Higher-capability model & No Examples & $-18.3$\% & 35.4\% & $+1.89$\% & 34.1\% \\
    Higher-capability model & With Examples & $-19.5$\% & 38.4\% & $+2.02$\% & 37.1\% \\
    \bottomrule
\end{tabular}

    }
    \vspace{0.1pc}
    {\flushleft \scriptsize
    \begin{spacing}{0.95}
        Notes: This table presents estimates of the measurement and decision-making benefits of leveraging the forecasts. Panel A presents the point estimation benefits, as measured by the MSE of the BLP. Panel B presents the decision-making benefits, as measured by the expected net value of launches. We assume the firm launches product change $i$ if and only if $\text{BLP}(\hat{\Delta}_i, \hat{\Delta}_{iA})$ exceeds a threshold $c$, with $c$ calibrated so the firm launches 20 percent of changes. For each product change $i$, we compute the outcome of interest without the forecast, $X_i(0)$, and with it, $X_i(\hat{\rho}_A)$, and take the percentage change $[X_i(\hat{\rho}_A) - X_i(0)]/X_i(0)$. The reported ``Change from forecast'' figure is the average of these percentage changes, weighted by the baseline outcome $X_i(0)$. The ``Equivalent sample size increase'' column reports the common percentage increase in every experiment's sample size that, absent the forecast, would match the corresponding change.
    \end{spacing}}
\end{table}

Higher description quality is associated with higher forecast information. Excluding descriptions rated low quality, the remainder of our sample splits into ``medium'' ($N=632$) or ``high'' ($N=911$) quality descriptions. Table \ref{tab:medium_high_quality} provides separate estimates of forecast information for these two groups. The point estimates of forecast information are more than twice as high for the high-quality descriptions, though the confidence intervals are relatively wide, and the difference is generally not statistically significant at conventional thresholds.

Sign-based metrics --- used in \citet{hut2026}, \citet{li2026}, \citet{benomar2026}, \citet{chen2025}, and \citet{rieder2026} --- suggest these forecasts are no better than random guessing, masking the prediction and decision-making benefits we uncover. In Table \ref{tab:sign_alignment}, we show that, across the four model-by-example combinations, the share of forecasts that match the sign of the A/B test estimate ranges from 50.6 to 51.5 percent --- statistically indistinguishable from random guessing --- despite the forecasts containing real information about true impacts. This reflects that our agentic AI forecasts struggle to predict the sign of product changes with near-zero effects. But, as discussed above, the forecasts are informative about product changes with large absolute effects. Because the economic value of improving estimation is concentrated in product changes with large absolute effects, these results show that sign-based metrics can give a misleading picture of a forecast's value.

\section{Limitations and Future Work}
\label{sec:limitations}

Our theoretical framework relies on three important simplifying assumptions. First, we consider a linear approximation of the forecast-value relationship (equation (\ref{eq:forecast_mc_1})). While the minimax results in section \ref{sec:model_robustness} show that no predictor, linear or otherwise, can guarantee better worst-case performance using only the first and second moments, the forecasts could still contain nonlinear information about the true values that forecast information, which is defined based on the linear projection, does not capture. Second, we assume conditional independence of the forecasts and empirical estimates (equation (\ref{eq:independence})). While this is natural in settings where the forecasts are generated without access to the empirical data, it is difficult to formally test in practice. Third, using our framework to forecast the value of new product changes requires that the relationship between forecasts and true values remain stable over time (section \ref{sec:estimation}). Absent such stability, applying our framework will not achieve the performance implied by estimates of forecast information.

Our empirical application is intended to be illustrative rather than a definitive assessment of the value of agentic AI forecasting in the context of A/B testing. We consider the impact of product changes from a single firm on a single outcome metric chosen in part because it has a relatively high signal-to-noise ratio and relatively direct causal pathways that the forecaster can reason about. We construct forecasts using only simple prompting of off-the-shelf LLMs. Our confidence intervals for forecast information are also wide in many cases, reflecting both our sample size and the concentration of information among a small number of large-impact product changes.

We see two important directions for future work. The first is incorporating forecast confidence. Our framework assumes the forecaster reports only a point forecast, with a single forecast information parameter $\rho_A$ applied to every product change. In practice, a forecaster --- human or AI agent --- is often more confident about some changes than others and can report a measure of that confidence. Future work should develop methods to calibrate reported confidence against actual forecast errors, allowing the weight placed on the forecast to vary across changes. \citet{vivalt2026} takes a step in this direction, eliciting predictive intervals alongside point forecasts of economics field experiments and showing that wider intervals identify larger forecast errors, suggesting that reported confidence already carries some of this information. The second is determining how best to forecast. We have already shown that in-context examples and deeper model reasoning can lead to more informative forecasts. But there are many other possibilities to consider, such as the emerging practice of generating agentic ``personas'' grounded in auxiliary information about the distribution of consumers' demographics and choice behavior \citep{benomar2026, hut2026}. Future work can use our theoretically-grounded measure of forecast information to determine which forecasting methodologies generate the highest business and economic value.

\bibliographystyle{aer}
\bibliography{references}

@article{bates_granger1969,
  author  = {Bates, J. M. and Granger, C. W. J.},
  title   = {The Combination of Forecasts},
  journal = {Journal of the Operational Research Society},
  volume  = {20},
  number  = {4},
  pages   = {451--468},
  year    = {1969},
  doi     = {10.1057/jors.1969.103}
}

@article{clemen1989,
  author  = {Clemen, Robert T.},
  title   = {Combining Forecasts: A Review and Annotated Bibliography},
  journal = {International Journal of Forecasting},
  volume  = {5},
  number  = {4},
  pages   = {559--583},
  year    = {1989},
  doi     = {10.1016/0169-2070(89)90012-5}
}

@article{dellavigna2018,
  author  = {DellaVigna, Stefano and Pope, Devin},
  title   = {Predicting Experimental Results: Who Knows What?},
  journal = {Journal of Political Economy},
  volume  = {126},
  number  = {6},
  pages   = {2410--2456},
  year    = {2018},
  doi     = {10.1086/699936}
}

@unpublished{dellavigna2026,
  author  = {DellaVigna, Stefano and Vivalt, Eva},
  title   = {Forecasting Social Science: Evidence from 100 Projects},
  year    = {2025},
  month   = {November},
  note    = {NBER Working Paper 34493, revised April 2026},
  doi     = {10.3386/w34493},
  url     = {https://www.nber.org/papers/w34493}
}

@unpublished{horton2026,
  author  = {Horton, John J. and Filippas, Apostolos and Manning, Benjamin S.},
  title   = {Large Language Models as Simulated Economic Agents: What Can We Learn from Homo Silicus?},
  year    = {2023},
  month   = {April},
  note    = {NBER Working Paper 31122, revised February 2026},
  doi     = {10.3386/w31122},
  url     = {https://www.nber.org/papers/w31122}
}

@unpublished{vivalt2026,
  author  = {Vivalt, Eva},
  title   = {Can Artificial Intelligence Forecast Treatment Effects in Economics?},
  year    = {2026},
  note    = {Working paper}
}

@article{ashokkumar2026,
  author  = {Ashokkumar, Ashwini and Hewitt, Luke and Ghezae, Isaias and Willer, Robb},
  title   = {Large language models can predict the results of social science experiments},
  journal = {Nature},
  volume  = {656},
  pages   = {115--122},
  year    = {2026},
  month   = {July},
  doi     = {10.1038/s41586-026-10742-x}
}

@inproceedings{benomar2026,
  author  = {Benomar, Ziyad and {\L}ajewska, Weronika and Perelli, Leonardo and Mansour, Saab},
  title   = {Data-Driven Persona-Conditioned Agents for {A/B} Test Simulation},
  booktitle = {Proceedings of the 2026 Conference on Empirical Methods in Natural Language Processing: Industry Track},
  pages   = {1323--1338},
  year    = {2026},
  month   = {October},
  address = {Budapest, Hungary},
  publisher = {Association for Computational Linguistics},
  url     = {https://aclanthology.org/2026.emnlp-industry.79/}
}

@article{benomar2026b,
  author  = {Benomar, Ziyad and Al Marjani, Aymen and Missault, Paul and Mansour, Saab},
  title   = {Augmented Hypothesis Testing with Persona-Based {LLM} Simulations},
  journal = {arXiv preprint arXiv:2609.24629},
  year    = {2026},
  month   = {September},
  doi     = {10.48550/arXiv.2609.24629},
  url     = {https://arxiv.org/abs/2609.24629}
}

@article{chen2025,
  author  = {Chen, Yaoyu and Hu, Yuheng and Lu, Yingda},
  title   = {Predicting Field Experiments with Large Language Models},
  journal = {arXiv preprint arXiv:2504.01167},
  year    = {2025},
  month   = {May},
  doi     = {10.48550/arXiv.2504.01167},
  url     = {https://arxiv.org/abs/2504.01167}
}

@article{zhang2025agentic,
  title   = {Agentic Economic Modeling},
  author  = {Zhang, Bohan and Li, Jiaxuan and Horta\c{c}su, Ali and Ye, Xiaoyang and Chernozhukov, Victor and Ni, Angelo and Huang, Edward W.},
  journal = {arXiv preprint arXiv:2510.25743},
  year    = {2025},
  month   = {October},
  doi     = {10.48550/arXiv.2510.25743},
  url     = {https://arxiv.org/abs/2510.25743}
}

@inproceedings{hut2026,
  author = {Hut, Stefan and Masoero, Lorenzo},
  title = {Can {AI} Agents Simulate {A/B} Test Outcomes? {A} Validation Framework for Agentic Experimentation},
  booktitle = {Proceedings of the Conference on Language Modeling (COLM)},
  year = {2026}
}

@incollection{newey1994,
  author = {Newey, Whitney K. and McFadden, Daniel},
  title = {Large Sample Estimation and Hypothesis Testing},
  booktitle = {Handbook of Econometrics},
  editor = {Engle, Robert F. and McFadden, Daniel},
  volume = {4},
  pages = {2111--2245},
  publisher = {Elsevier},
  year = {1994}
}

@inproceedings{arbour2026,
  author = {Arbour, David and Ben-Michael, Eli and Feller, Avi and Lal, Apoorva and Yuan, Lo-Hua},
  title = {{AI}-Assisted Variance Reduction in Randomized Experiments},
  booktitle = {Proceedings of the 32nd ACM SIGKDD Conference on Knowledge Discovery and Data Mining},
  year = {2026},
  publisher = {ACM}
}

@unpublished{broska2025,
  author = {Broska, David and Howes, Michael and van Loon, Austin},
  title = {The Mixed Subjects Design: Treating Large Language Models as Potentially Informative Observations},
  year = {2025},
  note = {SSRN Working Paper No. 5133034},
  url = {https://papers.ssrn.com/sol3/papers.cfm?abstract_id=5133034}
}

@article{angrist2024,
  author = {Angrist, Joshua and Hull, Peter and Pathak, Parag A. and Walters, Christopher},
  title = {Credible School Value-Added with Undersubscribed School Lotteries},
  journal = {Review of Economics and Statistics},
  volume = {106},
  number = {1},
  pages = {1--19},
  year = {2024},
  doi = {10.1162/rest_a_01149}
}

@article{angrist2017,
  author = {Angrist, Joshua and Hull, Peter and Pathak, Parag A. and Walters, Christopher},
  title = {Leveraging Lotteries for School Value-Added: Testing and Estimation},
  journal = {Quarterly Journal of Economics},
  volume = {132},
  number = {2},
  pages = {871--919},
  year = {2017},
  doi = {10.1093/qje/qjx001}
}

@article{azevedo2019,
  author = {Azevedo, Eduardo M. and Deng, Alex and Montiel Olea, Jos\'{e} L. and Weyl, E. Glen},
  title = {Empirical {B}ayes Estimation of Treatment Effects with Many {A/B} Tests: An Overview},
  journal = {AEA Papers and Proceedings},
  volume = {109},
  year = {2019},
  pages = {43--47},
  doi = {10.1257/pandp.20191003}
}

@article{azevedo2020,
  author = {Azevedo, Eduardo M. and Deng, Alex and Montiel Olea, Jos\'{e} L. and Rao, Justin and Weyl, E. Glen},
  title = {{A/B} Testing with Fat Tails},
  journal = {Journal of Political Economy},
  volume = {128},
  number = {12},
  year = {2020},
  pages = {4614--4672},
  doi = {10.1086/710607}
}

@article{bernard2024,
  author = {Bernard, David Rhys and Himmelstein, Mark and Karger, Ezra and Schoenegger, Philipp},
  title = {Forecasting Long-Run Causal Effects},
  journal = {Journal of Development Economics},
  volume = {183},
  pages = {103820},
  year = {2026},
  doi = {10.1016/j.jdeveco.2026.103820}
}

@article{gordon2026,
  author = {Gordon, Brett R. and Moakler, Robert and Zettelmeyer, Florian},
  title = {Predicted Incrementality by Experimentation ({PIE}) for Ad Measurement},
  journal = {arXiv preprint arXiv:2304.06828},
  year = {2026}
}

@unpublished{huang2024,
  author = {Huang, Ta-Wei and Ascarza, Eva and Israeli, Ayelet},
  title = {Incrementality Prediction: Synergizing Past Experiments for Intervention Personalization},
  year = {2024},
  note = {Harvard Business School Working Paper 24-076}
}

@article{persson2026,
  author = {Persson, Joel and Schultzberg, M{\aa}rten and Ankargren, Sebastian},
  title = {Statistical Foundations of {LLM}-Based {A/B} Testing: A Surrogacy Framework for Human Causal Inference},
  journal = {arXiv preprint arXiv:2606.17165},
  year = {2026}
}

@article{schultzberg2026,
  author  = {Schultzberg, M{\aa}rten},
  title   = {When Can You Ship on Evals Alone? {T}rial-Level Surrogacy for Offline Evaluation of {LLM} Systems},
  journal = {arXiv preprint arXiv:2610.10142},
  year    = {2026},
  month   = {October},
  doi     = {10.48550/arXiv.2610.10142},
  url     = {https://arxiv.org/abs/2610.10142}
}

@inproceedings{lu2026,
  author = {Lu, Yuxuan and Hsu, Ting-Yao and Gu, Hansu and Cui, Limeng and Xie, Yaochen and Headden, William and Yao, Bingsheng and Veeragouni, Akash and Liu, Jiapeng and Nag, Sreyashi and Wang, Jessie and Wang, Dakuo},
  title = {{Agent A/B}: Automated and Scalable {A/B} Testing on Live Websites with Interactive {LLM} Agents},
  booktitle = {Extended Abstracts of the 2026 CHI Conference on Human Factors in Computing Systems},
  year = {2026},
  publisher = {ACM},
  doi = {10.1145/3772363.3799039}
}

@article{li2026,
  title   = {SimGym: A Framework for {A/B} Test Simulation in E-Commerce with Traffic-Grounded {VLM} Agents},
  author  = {Li, Han and Malik, Vibhor and Zanjani Foumani, Zahra and Castelo, Alberto and Xie, Shuang and Fan, Ailin and Koay, Keat Yang and Zhu, Yuanzheng and Feghhi, Meysam and Uliana, Ronie and Zhang, Zhaoyu and Ocana Martins, Angelo and Zhao, Mingyu and Pelland, Francis and Faerman, Jonathan and LeBlanc, Nikolas and Glazer, Aaron and McNamara, Andrew and Wu, Zhong and Wang, Lingyun},
  journal = {arXiv preprint arXiv:2605.19219},
  year    = {2026},
  month   = {May},
  doi     = {10.48550/arXiv.2605.19219},
  url     = {https://arxiv.org/abs/2605.19219}
}

@article{rieder2026,
  author  = {Rieder, Tim and Schneider, Marian and Truss, Mario and Tsaplin, Vitaly and Rublea, Alina and Dere, Sinem and Chicharro Sanz, Francisco and Reiss, Tobias and Dogan, Mustafa Doga},
  title   = {{SimAB}: Simulating {A/B} Tests with Persona-Conditioned {AI} Agents for Rapid Design Evaluation},
  journal = {arXiv preprint arXiv:2603.01024},
  year    = {2026},
  month   = {March},
  doi     = {10.48550/arXiv.2603.01024},
  url     = {https://arxiv.org/abs/2603.01024}
}

@unpublished{Haq_etal2026,
  title   = {Revealing Life Preferences Through {LLMs}},
  author  = {Haq, Omar Abdel and Chandra, Amitabh and Jagelka, Tom{\'a}{\v{s}} and Luttmer, Erzo F. P. and Schwartzstein, Joshua},
  year    = {2026},
  month   = {May},
  note    = {NBER Working Paper 35185},
  doi     = {10.3386/w35185},
  url     = {https://www.nber.org/papers/w35185}
}

@article{soloviov2000,
  author  = {Soloviov, V. N.},
  title   = {Towards the Theory of Minimax-{B}ayesian Estimation},
  journal = {Theory of Probability and Its Applications},
  volume  = {44},
  number  = {4},
  pages   = {739--754},
  year    = {2000},
  doi     = {10.1137/S0040585X97977872}
}

@article{blackwell1953,
  author  = {Blackwell, David},
  title   = {Equivalent Comparisons of Experiments},
  journal = {The Annals of Mathematical Statistics},
  volume  = {24},
  number  = {2},
  pages   = {265--272},
  year    = {1953},
  doi     = {10.1214/aoms/1177729032}
}

@article{dytso2018,
  author  = {Dytso, Alex and Bustin, Ronit and Poor, H. Vincent and Shamai, Shlomo},
  title   = {Analytical Properties of Generalized Gaussian Distributions},
  journal = {Journal of Statistical Distributions and Applications},
  volume  = {5},
  number  = {1},
  pages   = {6},
  year    = {2018},
  doi     = {10.1186/s40488-018-0088-5}
}

@unpublished{demichele_debartolo2025,
  author = {De Michele, Carlo and De Bartolo, Samuele},
  title  = {Skewness-Kurtosis: Small Samples and Power-Law Behavior},
  year   = {2025},
  note   = {arXiv:2506.16906}
}

@unpublished{chou2026,
  author = {Chou, Winston and Schultzberg, M{\aa}rten and Yuan, Lo-Hua and Zheng, Wenjing and Feller, Avi and Holtz, David and Machmouchi, Widad and Schmit, Sven and Bhat, Gagan and Ejdemyr, Simon and Hannan, Veronica and Hartwig, Amy and Islam, Mahnaz and Kallus, Nathan and Karp, Jeremy and Kretschman, Kyle and Li, Hannah and McQueen, James and Miller, Evan and Stier, Nicolas and Taylor, Sean},
  title  = {From More to Better: Causal Inference and Digital Experimentation in the Age of {AI}},
  year   = {2026},
  note   = {arXiv:2611.16335}
}

@article{andrews_moon_shapiro2026,
  author  = {Andrews, Isaiah and Moon, Sarah and Shapiro, Jesse M.},
  title   = {In Praise of the {B}ayesian Bootstrap},
  journal = {Journal of Economic Perspectives},
  volume  = {40},
  number  = {4},
  pages   = {137--158},
  year    = {2026}
}

\clearpage
\appendix

\makeatletter
\@addtoreset{table}{section}
\@addtoreset{figure}{section}
\makeatother
\renewcommand{\thetable}{\Alph{section}\arabic{table}}
\renewcommand{\thefigure}{\Alph{section}\arabic{figure}}

\section{Appendix: Proofs}
\label{sec:appendix_proofs}

\noindent \textbf{Lemma 1.} \emph{Let $Y$ be a scalar random variable with variance $\sigma_Y^2$, and let $\boldsymbol{X}$ be a random vector with nonsingular variance matrix $\boldsymbol{\Sigma}$ and $\boldsymbol{c} = \text{Cov}(\boldsymbol{X}, Y)$. The best linear predictor (BLP) of $Y$ given $\boldsymbol{X}$ has coefficients $\boldsymbol{b} = \boldsymbol{\Sigma}^{-1}\boldsymbol{c}$ and $\text{MSE} = \sigma_Y^2 - \boldsymbol{c}'\boldsymbol{\Sigma}^{-1}\boldsymbol{c}$.}

\noindent \emph{Proof.} The coefficients follow directly from the population OLS normal equations. For the MSE:

\vspace{-1pc}
\begin{align}
    \text{MSE} &= \text{Var}\left(Y - \boldsymbol{b}'\boldsymbol{X}\right) \\
    &= \sigma_Y^2 - 2\boldsymbol{b}'\boldsymbol{c} + \boldsymbol{b}'\boldsymbol{\Sigma}\boldsymbol{b} \\
    &= \sigma_Y^2 - \boldsymbol{c}'\boldsymbol{\Sigma}^{-1}\boldsymbol{c}
\end{align}

\noindent where the first equality leverages the fact that the BLP residual has mean zero by construction.
\hfill $\square$

\vspace{1pc}

\noindent \textbf{Proposition \ref{prop:forecast_info} (Properties of forecast information).} \emph{Under equations (\ref{eq:prior}) through (\ref{eq:independence}):}

\begin{enumerate}
    \item \emph{Forecast information can alternatively be expressed as}
\begin{equation}
    \rho_A = \text{Corr}\big(\Delta_i, \hDelta_{iA}\big)^2
\end{equation}
\emph{or as}
\begin{equation}
    \rho_A = \frac{\text{Var}\left(\text{BLP}\big(\hDelta_{iA}\big)\right)}{\text{Var}\left(\Delta_i\right)}
\end{equation}

    \item \emph{The best linear predictor (BLP) of the true value $\Delta_i$ given $\hDelta_{iA}$ is given by}
\begin{equation}
    \text{BLP}\big(\hDelta_{iA}\big)=\mu+\rho_A\left(\hDelta_{iA}^d-\mu\right)
\end{equation}

    \item \emph{The BLP of $\Delta_i$ given both the empirical estimate $\hat{\Delta}_i$ and the auxiliary forecast $\hat{\Delta}_{iA}$ is given by:}
\begin{equation}
    \text{BLP}\left(\hat{\Delta}_i, \hat{\Delta}_{iA}\right) = \mu + \frac{\sigma^2(1-\rho_A)(\hDelta_i-\mu)+\tau_i^2\rho_A(\hDelta_{iA}^d-\mu)}{\tau_i^2+\sigma^2(1-\rho_A)}
\end{equation}
\end{enumerate}

\noindent \emph{Proof.} \emph{Part 1.}
We have
\begin{align}
E(\hDelta_{iA})&=\alpha_0+\alpha_1\mu \\
\text{Cov}(\hDelta_{iA},\Delta_i)&=\alpha_1\sigma^2 \\
\text{Var}(\hDelta_{iA})&=\alpha_1^2\sigma^2 +\sigma_A^2
\end{align}
so $\rho_A \equiv \alpha_1^2\sigma^2/(\alpha_1^2\sigma^2+\sigma_A^2) = \text{Cov}(\hDelta_{iA},\Delta_i)^2/(\sigma^2\text{Var}(\hDelta_{iA})) = \text{Corr}(\Delta_i,\hDelta_{iA})^2$, establishing the first expression. By Lemma 1 with $Y=\Delta_i$ and $X=\hDelta_{iA}$, the BLP coefficient is $b=\text{Cov}(\hDelta_{iA},\Delta_i)/\text{Var}(\hDelta_{iA})$, so $\text{Var}(\text{BLP}(\hDelta_{iA}))=b^2\text{Var}(\hDelta_{iA})=\text{Cov}(\hDelta_{iA},\Delta_i)^2/\text{Var}(\hDelta_{iA})=\rho_A\sigma^2$. Dividing by $\text{Var}(\Delta_i)=\sigma^2$ establishes the second expression.

\noindent \emph{Part 2.} By Part 1, $b=\text{Cov}(\hDelta_{iA},\Delta_i)/\text{Var}(\hDelta_{iA})=\alpha_1\sigma^2/(\alpha_1^2\sigma^2+\sigma_A^2)=\rho_A/\alpha_1$. The BLP is $\mu + b(\hDelta_{iA} - E(\hDelta_{iA})) = \mu + (\rho_A / \alpha_1)(\hDelta_{iA} - \alpha_0 - \alpha_1 \mu) = \mu + \rho_A(\hDelta_{iA}^d - \mu)$.

\noindent \emph{Part 3.} By Lemma 1, $\boldsymbol{b}=\boldsymbol{\Sigma}^{-1}\boldsymbol{c}$ where $\boldsymbol{c}=\text{Cov}(\boldsymbol{X}_i,\Delta_i)$ and $\boldsymbol{\Sigma}=\text{Var}(\boldsymbol{X}_i)$ with $\boldsymbol{X}_i=(\hat{\Delta}_i,\hat{\Delta}_{iA})'$. Under equations (\ref{eq:prior}) through (\ref{eq:independence}):
\begin{equation}
    \boldsymbol{c} = \begin{pmatrix} \sigma^2 \\ \alpha_1 \sigma^2 \end{pmatrix}, \quad
    \boldsymbol{\Sigma} = \begin{pmatrix} \sigma^2 + \tau_i^2 & \alpha_1 \sigma^2 \\ \alpha_1 \sigma^2 & \alpha_1^2 \sigma^2 + \sigma_A^2 \end{pmatrix}.
\end{equation}
The determinant is $|\boldsymbol{\Sigma}| = \sigma_A^2\sigma^2 + \tau_i^2(\alpha_1^2\sigma^2 + \sigma_A^2) = \sigma^2\tau_i^2\sigma_A^2/\lambda_i$, where $\lambda_i = (1/\sigma^2+1/\tau_i^2+\alpha_1^2/\sigma_A^2)^{-1}$, so
\begin{equation}
    \boldsymbol{b} = \frac{1}{|\boldsymbol{\Sigma}|} \begin{pmatrix} \sigma^2\sigma_A^2 \\ \alpha_1\sigma^2\tau_i^2 \end{pmatrix} = \begin{pmatrix} \lambda_i/\tau_i^2 \\ \alpha_1\lambda_i/\sigma_A^2 \end{pmatrix}.
\end{equation}
Using $\hat{\Delta}_{iA} - \alpha_0 - \alpha_1\mu = \alpha_1(\hDelta_{iA}^d-\mu)$, the BLP is $\mu + \boldsymbol{b}'(\boldsymbol{X}_i - E(\boldsymbol{X}_i)) = \mu + \lambda_i\left[(\hat{\Delta}_i-\mu)/\tau_i^2 + (\alpha_1^2/\sigma_A^2)(\hDelta_{iA}^d-\mu)\right]$. Since $\alpha_1^2/\sigma_A^2 = \rho_A/(\sigma^2(1-\rho_A))$, $\lambda_i$ simplifies to $\sigma^2(1-\rho_A)\tau_i^2/[\tau_i^2+\sigma^2(1-\rho_A)]$, and substituting establishes the claim. \hfill $\square$

\vspace{1pc}

\noindent \textbf{Proposition \ref{prop:mse_value} (The value of auxiliary forecasts in point estimation).} \emph{Consider the MSE of the BLP of $\Delta_i$ formed from $\hat{\Delta}_i$ and $\hat{\Delta}_{iA}$, $\text{MSE}(\hat{\Delta}_i, \hat{\Delta}_{iA})$. Under equations (\ref{eq:prior}) through (\ref{eq:independence}), $\rho_A$ is a sufficient statistic for the forecast content in forming $\text{MSE}(\hat{\Delta}_i, \hat{\Delta}_{iA})$, and $\text{MSE}(\hat{\Delta}_i, \hat{\Delta}_{iA})$ is strictly decreasing in $\rho_A$ when $\sigma^2 > 0$ and $\tau_i^2 > 0$. In particular,}
\begin{equation}
    \text{MSE}\left(\hat{\Delta}_i, \hat{\Delta}_{iA}\right) = \frac{\sigma^2 \left(1 - \rho_A\right) \tau_i^2}{\sigma^2\left(1 - \rho_A\right) + \tau_i^2} \label{eq:appendix_mse_both}
\end{equation}
\emph{The proportional reduction in MSE from adding the forecast to the empirical estimate is:}
\begin{equation}
    \frac{\text{MSE}\left(\hat{\Delta}_i\right) - \text{MSE}\left(\hat{\Delta}_i, \hat{\Delta}_{iA}\right)}{\text{MSE}\left(\hat{\Delta}_i\right)} = \frac{\rho_A \cdot \tau_i^2}{\sigma^2\left(1 - \rho_A\right) + \tau_i^2} \label{eq:appendix_marginal_value}
\end{equation}

\noindent \emph{Proof.} Recalling that $\text{MSE}(\cdot)$ is the mean squared error of the BLP of $\Delta_i$ given the arguments, this follows from Lemma 1 and Part 3 of Proposition \ref{prop:forecast_info}. Applying Lemma 1 with $\boldsymbol{c}$, $\boldsymbol{\Sigma}$, and $|\boldsymbol{\Sigma}|$ from Part 3 of the proof of Proposition \ref{prop:forecast_info} yields:

\vspace{-1pc}
\begin{align}
    \text{MSE}(\hat{\Delta}_i, \hat{\Delta}_{iA}) &=  \frac{\sigma^2\sigma_A^2\tau_i^2}{|\boldsymbol{\Sigma}|} \label{eq:prop3_step1} \\
    &=  \frac{\sigma^2(1-\rho_A)\tau_i^2}{\sigma^2(1-\rho_A) + \tau_i^2} \label{eq:prop3_step2}
\end{align}

\noindent where equation (\ref{eq:prop3_step2}) follows from dividing numerator and denominator of equation (\ref{eq:prop3_step1}) by $\alpha_1^2\sigma^2 + \sigma_A^2$ and leveraging $1 - \rho_A = \sigma_A^2 / (\alpha_1^2\sigma^2 + \sigma_A^2)$. Equation (\ref{eq:appendix_mse_both}) depends on the forecast parameters $(\alpha_0, \alpha_1, \sigma_A^2)$ only through $\rho_A$, so $\rho_A$ is a sufficient statistic for $\text{MSE}(\hat{\Delta}_i, \hat{\Delta}_{iA})$. The scalar case gives $\text{MSE}(\hat{\Delta}_i) = \sigma^2\tau_i^2 / (\sigma^2 + \tau_i^2)$, and the proportional reduction follows immediately. For the comparative statics, differentiating equation (\ref{eq:appendix_mse_both}) gives $\partial \text{MSE}(\hat{\Delta}_i, \hat{\Delta}_{iA}) / \partial \rho_A = -\sigma^2 \tau_i^4 / [\sigma^2(1-\rho_A) + \tau_i^2]^2 < 0$, and differentiating equation (\ref{eq:appendix_marginal_value}) gives $\tau_i^2 (\sigma^2 + \tau_i^2) / [\sigma^2(1-\rho_A) + \tau_i^2]^2 > 0$, both for any $\sigma^2 > 0$ and $\tau_i^2 > 0$. \hfill $\square$

\vspace{1pc}

\begin{comment}
\noindent \textbf{Corollary \ref{cor:value} (The value of auxiliary forecasts in decision making).}
The debiased forecast is conditionally independent of $\hat{\Delta}_i$ and satisfies
\[
    \frac{\hat{\Delta}_{iA}-\alpha_0}{\alpha_1}
    \mid \Delta_i
    \sim
    N\left(\Delta_i,\frac{\sigma_A^2}{\alpha_1^2}\right).
\]
Because
\[
    \frac{n_{iA}}{n_i}
    =
    \frac{\tau_i^2}{\sigma_A^2/\alpha_1^2},
\]
it has the same precision as $n_{iA}$ additional observations. The resulting posteriors, and hence expected decision values, are identical. \hfill $\square$
\end{comment}

\noindent \textbf{Proposition \ref{prop:launch_value} (The value of auxiliary forecasts in decision making).} \emph{Consider a firm that launches product change $i$ if and only if $\text{BLP}(\hat{\Delta}_i, \hat{\Delta}_{iA})$ exceeds a threshold $c_i$, capturing net value $\Delta_i - c_i$ per launch, and let $V_i$ denote the expected net value from the launch decision. Under equations (\ref{eq:prior}) through (\ref{eq:independence}) and the additional assumption that $\hat{\Delta}_{iA}$ and $\Delta_i$ are jointly normal, $\rho_A$ is a sufficient statistic for the forecast content when determining $V_i$, and $V_i$ is strictly increasing in $\rho_A$ when $\sigma^2 > 0$ and $\tau_i^2 > 0$. In particular,}
\begin{equation}
    V_i = \left(\mu - c_i\right) \Phi\left(\frac{\mu - c_i}{\tilde{\sigma}_i}\right) + \tilde{\sigma}_i \phi\left(\frac{\mu - c_i}{\tilde{\sigma}_i}\right)
\end{equation}
\emph{where:}
\begin{equation}
    \tilde{\sigma}_i^2 = \frac{\sigma^2 \left(\sigma^2\left(1 - \rho_A\right) + \rho_A \tau_i^2\right)}{\sigma^2\left(1 - \rho_A\right) + \tau_i^2}
\end{equation}

\noindent \emph{Proof.} The joint normality of $\hat{\Delta}_{iA}$ and $\Delta_i$, together with $\hat{\Delta}_i \mid \Delta_i \sim N(\Delta_i, \tau_i^2)$ and the conditional independence in equation (\ref{eq:independence}), implies that $(\Delta_i, \hat{\Delta}_i, \hat{\Delta}_{iA})$ are jointly normal. Write $\Delta_i = \text{BLP}_i + e_i$ where $\text{BLP}_i = \text{BLP}(\hat{\Delta}_i, \hat{\Delta}_{iA})$ and $e_i$ is the BLP residual. By the projection property, $\text{Cov}(e_i, \text{BLP}_i) = 0$, and under joint normality this implies $e_i \perp \text{BLP}_i$. Since $E(e_i) = 0$:

\vspace{-1pc}
\begin{align}
    V_i &= E\left(\left(\Delta_i - c_i\right) \cdot 1(\text{BLP}_i > c_i)\right) \nonumber \\
    &= E\left(\left(\text{BLP}_i - c_i + e_i\right) \cdot 1(\text{BLP}_i > c_i)\right) \nonumber \\
    &= E\left(\left(\text{BLP}_i - c_i\right) \cdot 1(\text{BLP}_i > c_i)\right) + E(e_i) \cdot \Pr(\text{BLP}_i > c_i) \nonumber \\
    &= E\left(\left(\text{BLP}_i - c_i\right) \cdot 1(\text{BLP}_i > c_i)\right)
\end{align}

\noindent where the second equality substitutes $\Delta_i = \text{BLP}_i + e_i$, the third equality uses $e_i \perp \text{BLP}_i$, and the fourth uses $E(e_i) = 0$. Because $e_i \perp \text{BLP}_i$, we have $\text{Var}(\text{BLP}_i) = \sigma^2 - \text{Var}(e_i) = \sigma^2 - \text{MSE}(\hat{\Delta}_i, \hat{\Delta}_{iA}) = \tilde{\sigma}_i^2$, where the second equality follows from Lemma 1. Substituting the MSE from Proposition \ref{prop:mse_value} gives $\tilde{\sigma}_i^2 = \sigma^2(\sigma^2(1 - \rho_A) + \rho_A \tau_i^2) / (\sigma^2(1 - \rho_A) + \tau_i^2)$. Therefore $\text{BLP}_i \sim N(\mu, \tilde{\sigma}_i^2)$, and the closed form follows from the standard formula for the mean of a truncated normal random variable, multiplied by the probability that $\text{BLP}_i$ exceeds $c_i$:
\begin{equation}
    V_i = \left(\mu - c_i\right) \Phi\!\left(\frac{\mu - c_i}{\tilde{\sigma}_i}\right) + \tilde{\sigma}_i \, \phi\!\left(\frac{\mu - c_i}{\tilde{\sigma}_i}\right). \label{eq:prop4_g}
\end{equation}
This establishes the closed form. By Proposition \ref{prop:mse_value}, $\text{MSE}(\hat{\Delta}_i, \hat{\Delta}_{iA})$ depends on the forecast parameters only through $\rho_A$, so $\tilde{\sigma}_i^2 = \sigma^2 - \text{MSE}(\hat{\Delta}_i, \hat{\Delta}_{iA})$ and hence $V_i$ does as well; thus $\rho_A$ is a sufficient statistic for $V_i$. Differentiating equation (\ref{eq:prop4_g}) with respect to $\tilde{\sigma}_i$ gives $\phi((\mu - c_i)/\tilde{\sigma}_i) > 0$, so $V_i$ is strictly increasing in $\tilde{\sigma}_i$. By Proposition \ref{prop:mse_value}, $\text{MSE}(\hat{\Delta}_i, \hat{\Delta}_{iA})$ is strictly decreasing in $\rho_A$ for any $\sigma^2 > 0$ and $\tau_i^2 > 0$, so $\tilde{\sigma}_i^2 = \sigma^2 - \text{MSE}(\hat{\Delta}_i, \hat{\Delta}_{iA})$ is strictly increasing in $\rho_A$. Therefore $V_i$ is strictly increasing in $\rho_A$. \hfill $\square$

\vspace{1pc}

\noindent \textbf{Proposition \ref{prop:decision_value} (The ranking of auxiliary forecasts in general decision problems).} \emph{Suppose that $\sigma^2>0$ and that two auxiliary forecasting methods satisfy the preceding conditions, with $\rho_{A1}\geq\rho_{A2}>0$. Consider any Borel action set $\mathcal{A}\subseteq\mathbb{R}^k$, which may be discrete or continuous, and any jointly measurable payoff function $\pi(a,\Delta_i)$. Assume that the relevant conditional expectations are well defined, that the maxima below are attained by measurable choices, and that the resulting optimal payoffs have finite expectations. Then}
\begin{equation}
E\left[
\max_{a\in\mathcal{A}}
E\left[\pi(a,\Delta_i)\mid\hat{\Delta}_{iA}^{1}\right]
\right]
\geq
E\left[
\max_{a\in\mathcal{A}}
E\left[\pi(a,\Delta_i)\mid\hat{\Delta}_{iA}^{2}\right]
\right].
\end{equation}
\emph{The same ranking holds when each forecast is combined with the same empirical estimate:}
\begin{equation}
E\left[
\max_{a\in\mathcal{A}}
E\left[\pi(a,\Delta_i)\mid\hat{\Delta}_i,\hat{\Delta}_{iA}^{1}\right]
\right]
\geq
E\left[
\max_{a\in\mathcal{A}}
E\left[\pi(a,\Delta_i)\mid\hat{\Delta}_i,\hat{\Delta}_{iA}^{2}\right]
\right].
\end{equation}
\emph{If $\rho_{A1}=\rho_{A2}$, both inequalities hold with equality for every such $\mathcal{A}$ and $\pi$.}

\noindent \emph{Proof.} The definition of forecast information implies that, for each $m\in\{1,2\}$,
\begin{equation}
    \text{Var}\left(\frac{u_{iA}^{m}}{\alpha_{1m}}\right)
    =\sigma^2\frac{1-\rho_{Am}}{\rho_{Am}}.
    \label{eq:proof_calibrated_error_variance}
\end{equation}
Because $r\mapsto(1-r)/r$ is decreasing on $(0,1]$, $\rho_{A1}\geq\rho_{A2}>0$ implies
\begin{equation}
    \text{Var}\left(\frac{u_{iA}^{1}}{\alpha_{11}}\right)
    \leq
    \text{Var}\left(\frac{u_{iA}^{2}}{\alpha_{12}}\right).
\end{equation}
Conditional independence and $u_{iA}^{1}/\alpha_{11}\perp\Delta_i$ imply that $u_{iA}^{1}/\alpha_{11}$ is independent of $(\Delta_i,\hat{\Delta}_i)$. Let $s_m=\sigma_{Am}/|\alpha_{1m}|$. Since $u_{iA}^{m}\sim F_{\sigma_{Am}}$ and $1/|\alpha_{1m}|\geq 0$, the scale property gives $u_{iA}^{m}/|\alpha_{1m}|\sim F_{s_m}$; because $F_{s_m}$ is symmetric, multiplying by $\text{sign}(\alpha_{1m})$ leaves the distribution unchanged, so $u_{iA}^{m}/\alpha_{1m}\sim F_{s_m}$ regardless of the sign of $\alpha_{1m}$. On an extension of the probability space, take $\xi_i$ to be an independent copy of $\eta_{s_1,s_2}$, independent of $(\Delta_i,\hat{\Delta}_i,\hat{\Delta}_{iA}^{1})$. The added-noise property then gives
\begin{equation}
    \frac{u_{iA}^{2}}{\alpha_{12}}
    \overset{d}{=}
    \frac{u_{iA}^{1}}{\alpha_{11}}+\xi_i.
    \label{eq:proof_independent_noise}
\end{equation}
Consider the composition that deterministically recalibrates method 1's forecast, adds $\xi_i$, and then applies the inverse of method 2's recalibration. Conditional on any possible value $\delta$ of $\Delta_i$,
\begin{equation}
    \left(
    \frac{\hat{\Delta}_{iA}^{1}-\alpha_{01}}{\alpha_{11}}
    +\xi_i
    \right)
    \Bigg|\Delta_i=\delta
    \overset{d}{=}
    \delta+\frac{u_{iA}^{2}}{\alpha_{12}},
\end{equation}
which is the conditional distribution of method 2's recalibrated forecast. Applying the inverse of method 2's known affine recalibration therefore produces the conditional distribution of method 2's raw forecast. This composition defines a state-independent Markov kernel from method 1's forecast to method 2's forecast, so method 2 is a garbling of method 1.

When the empirical estimate is also observed, apply the same kernel to the forecast while leaving $\hat{\Delta}_i$ unchanged. Conditional independence implies that the resulting pair has the same conditional joint distribution as $(\hat{\Delta}_i,\hat{\Delta}_{iA}^{2})$ given every $\Delta_i$. Thus, method 1 Blackwell-dominates method 2 both with and without the empirical estimate \citep{blackwell1953}. This construction is used only to establish the conditional-expectation comparison below; no step in the firm's decision problem requires it to generate method 2's forecast from method 1's forecast.

To establish the payoff inequalities directly, let $X_i$ denote the information under method 1 and let $Y_i$ denote the corresponding method-2 information produced by the kernel. For the forecast-only comparison, $X_i=\hat{\Delta}_{iA}^{1}$; for the combined comparison, $X_i=(\hat{\Delta}_i,\hat{\Delta}_{iA}^{1})$. In either case, $\Delta_i\rightarrow X_i\rightarrow Y_i$ forms a Markov chain. Let $K_i(d\delta\mid x)$ be a regular conditional distribution of $\Delta_i$ given $X_i=x$, and define the jointly measurable function
\begin{equation}
    g(a,x)=\int \pi(a,\delta)K_i(d\delta\mid x).
\end{equation}
Thus, $g(a,X_i)$ is a version of $E[\pi(a,\Delta_i)\mid X_i]$. The Markov property implies that, for any measurable method-2 decision rule $d(Y_i)$,
\begin{equation}
    E\left[\pi(d(Y_i),\Delta_i)\mid Y_i\right]
    =E\left[g(d(Y_i),X_i)\mid Y_i\right].
\end{equation}
Let $a_2^*(Y_i)$ be an optimal action under method 2. By assumption, it can be chosen measurably. Therefore,
\begin{equation}
    E\left[\max_{a\in\mathcal{A}}g(a,X_i)\mid Y_i\right]
    \geq
    E\left[g(a_2^*(Y_i),X_i)\mid Y_i\right]
    =
    \max_{a\in\mathcal{A}}E\left[g(a,X_i)\mid Y_i\right].
    \label{eq:proof_conditional_max}
\end{equation}
Taking expectations establishes equations \eqref{eq:decision_value_forecast_only} and \eqref{eq:decision_value_combined}.

Suppose that the method-1 optimal action $a_1^*(X_i)$ is unique almost surely. Equality in equation \eqref{eq:proof_conditional_max} holds if and only if $a_2^*(Y_i)$ also maximizes $g(a,X_i)$ almost surely. By uniqueness, this is equivalent to $a_1^*(X_i)=a_2^*(Y_i)$ almost surely, or to $a_1^*(X_i)$ being measurable with respect to $Y_i$. The payoff inequality is therefore strict if and only if the conditional distribution of $a_1^*(X_i)$ given $Y_i$ is nondegenerate on a set of positive probability.

If $\rho_{A1}=\rho_{A2}$, the two recalibrated errors have the same scale and hence the same distribution within the common error family. Because each raw forecast is a known invertible affine transformation of its recalibrated forecast, each method can be transformed deterministically into an experiment with the conditional distribution of the other. For the combined comparison, the same transformations leave $\hat{\Delta}_i$ unchanged, and conditional independence gives the conditional joint distribution of the empirical estimate and the other method's forecast. The two methods are therefore Blackwell equivalent, so both payoff inequalities hold with equality. \hfill $\square$

\vspace{1pc}

\noindent \textbf{Proposition \ref{prop:robust_information} (Robust optimality of the BLP).} \emph{Suppose that $\sigma^2>0$ and $\text{Var}(\hat{\Delta}_{iA})>0$.}
\begin{enumerate}
\item \emph{Among all measurable predictors $g(\hDelta_{iA})$, $\text{BLP}(\hat{\Delta}_{iA})$ minimizes worst-case MSE over $\mathcal{P}_{iA}$:}
\begin{align}
&\inf_g\sup_{P\in\mathcal{P}_{iA}}
E_P\left[\left(\Delta_i-g(\hat{\Delta}_{iA})\right)^2\right] \nonumber \\
&\qquad=\operatorname{MSE}(\hat{\Delta}_{iA})
=\sigma^2(1-\rho_A). \label{eq:appendix_rho_minimax_information}
\end{align}
\emph{The forecast-only BLP attains this minimax value under every distribution in $\mathcal{P}_{iA}$. Thus, $\rho_A$ is exactly the fraction of baseline MSE that this robustly optimal predictor eliminates. Equivalently, $\rho_A$ is the best guarantee for the fraction of variation of $\Delta_i$ that can be explained by $\hDelta_{iA}$:}
\begin{equation}
    \rho_A
    = \inf_{P\in\mathcal{P}_{iA}}
    \frac{\text{Var}_P\left(E_P\left(\Delta_i\mid\hat{\Delta}_{iA}\right)\right)}{\sigma^2}. \label{eq:appendix_rho_robust_information}
\end{equation}
\emph{A jointly normal distribution with the specified moments is least favorable for the minimax problem and attains the infimum in equation (\ref{eq:appendix_rho_robust_information}).}

\item \emph{Among all measurable predictors $g(\hDelta_i,\hDelta_{iA})$, $\text{BLP}(\hDelta_i,\hat{\Delta}_{iA})$ minimizes worst-case MSE over $\mathcal{P}_i$:}
\begin{align}
&\inf_g\sup_{P\in\mathcal{P}_i} E_P\left[\left(\Delta_i-g(\hat{\Delta}_i,\hat{\Delta}_{iA})\right)^2\right] \nonumber \\
&\qquad = \operatorname{MSE}(\hat{\Delta}_i,\hat{\Delta}_{iA})
=\frac{\sigma^2(1-\rho_A)\tau_i^2}{\sigma^2(1-\rho_A)+\tau_i^2}. \label{eq:appendix_rho_minimax_combined}
\end{align}
\emph{The combined BLP attains this minimax value under every distribution in $\mathcal{P}_i$. A jointly normal distribution with the specified moments is least favorable.}
\end{enumerate}

\noindent \emph{Proof.} \emph{Part 1.} Define
\begin{equation}
    g_A^*(\hat{\Delta}_{iA})
    =\mu+\frac{\alpha_1\sigma^2}{\alpha_1^2\sigma^2+\sigma_A^2}
    \left(\hat{\Delta}_{iA}-\alpha_0-\alpha_1\mu\right),
\end{equation}
which is $\text{BLP}(\hat{\Delta}_{iA})$. Its MSE depends only on the fixed first and second moments. Thus, for every $P\in\mathcal{P}_{iA}$,
\begin{equation}
    E_P\left[\left(\Delta_i-g_A^*(\hat{\Delta}_{iA})\right)^2\right]
    =\sigma^2-\frac{\alpha_1^2\sigma^4}{\alpha_1^2\sigma^2+\sigma_A^2}
    =\sigma^2(1-\rho_A).
\end{equation}
Under the possibly degenerate joint Gaussian distribution with these fixed moments, $g_A^*(\hat{\Delta}_{iA})=E(\Delta_i\mid\hat{\Delta}_{iA})$. Consequently, for every measurable predictor $g$ with finite MSE,
\begin{align}
    E\left[\left(\Delta_i-g(\hat{\Delta}_{iA})\right)^2\right]
    &=\sigma^2(1-\rho_A)
    +E\left[\left(g_A^*(\hat{\Delta}_{iA})-g(\hat{\Delta}_{iA})\right)^2\right] \\
    &\geq\sigma^2(1-\rho_A).
\end{align}
The BLP therefore attains the minimax MSE in equation (\ref{eq:appendix_rho_minimax_information}), and the joint Gaussian is least favorable. The minimax conclusion and the least-favorable Gaussian follow directly from Theorem 2.1 of \citet{soloviov2000}, applied to the singleton covariance class determined by the fixed moments in $\mathcal{P}_{iA}$, with $\hat{\Delta}_{iA}$ as the observed signal and $\Delta_i$ as the quantity being estimated. The value $\sigma^2(1-\rho_A)$ is the application-specific expression obtained by evaluating the theorem's general minimax-MSE formula under our moment restrictions. We verify these claims directly.

We next establish equation (\ref{eq:appendix_rho_robust_information}). For any $P\in\mathcal{P}_{iA}$, the law of iterated expectations and the Cauchy--Schwarz inequality imply
\begin{align}
    \text{Cov}_P\left(\Delta_i,\hat{\Delta}_{iA}\right)^2
    &=\text{Cov}_P\left(E_P\left(\Delta_i\mid\hat{\Delta}_{iA}\right),\hat{\Delta}_{iA}\right)^2 \\
    &\leq \text{Var}_P\left(E_P\left(\Delta_i\mid\hat{\Delta}_{iA}\right)\right)
    \text{Var}_P\left(\hat{\Delta}_{iA}\right).
\end{align}
The moments defining $\mathcal{P}_{iA}$ and Proposition \ref{prop:forecast_info} therefore give
\begin{equation}
    \frac{\text{Var}_P\left(E_P\left(\Delta_i\mid\hat{\Delta}_{iA}\right)\right)}{\sigma^2}
    \geq
    \frac{\text{Cov}_P\left(\Delta_i,\hat{\Delta}_{iA}\right)^2}
    {\sigma^2\text{Var}_P\left(\hat{\Delta}_{iA}\right)}
    =\rho_A.
\end{equation}
Under the possibly degenerate joint Gaussian distribution with the fixed moments defining $\mathcal{P}_{iA}$,
\begin{equation}
    E\left(\Delta_i\mid\hat{\Delta}_{iA}\right)
    =\mu+\frac{\alpha_1\sigma^2}{\alpha_1^2\sigma^2+\sigma_A^2}
    \left(\hat{\Delta}_{iA}-\alpha_0-\alpha_1\mu\right),
\end{equation}
so the preceding inequality holds with equality. This establishes equation (\ref{eq:appendix_rho_robust_information}).

\noindent \emph{Part 2.} The argument parallels Part 1 with $\boldsymbol{X}_i=(\hat{\Delta}_i,\hat{\Delta}_{iA})'$ in place of $\hat{\Delta}_{iA}$. By Part 3 of the proof of Proposition \ref{prop:forecast_info}, $\text{BLP}(\hat{\Delta}_i,\hat{\Delta}_{iA})$'s coefficients and MSE, $\sigma^2(1-\rho_A)\tau_i^2/[\sigma^2(1-\rho_A)+\tau_i^2]$, depend only on the fixed first and second moments defining $\mathcal{P}_i$, so this MSE is attained under every $P\in\mathcal{P}_i$. Under the possibly degenerate joint Gaussian distribution with these moments, $\text{BLP}(\hat{\Delta}_i,\hat{\Delta}_{iA})=E(\Delta_i\mid\hat{\Delta}_i,\hat{\Delta}_{iA})$, so for every measurable predictor $g$ with finite MSE, the orthogonality of conditional-expectation residuals gives
\begin{align}
E\left[\left(\Delta_i-g(\hat{\Delta}_i,\hat{\Delta}_{iA})\right)^2\right]
&=\operatorname{MSE}(\hat{\Delta}_i,\hat{\Delta}_{iA})+E\left[\left(\text{BLP}(\hat{\Delta}_i,\hat{\Delta}_{iA})-g(\hat{\Delta}_i,\hat{\Delta}_{iA})\right)^2\right]\\
&\geq\operatorname{MSE}(\hat{\Delta}_i,\hat{\Delta}_{iA}).
\end{align}
The combined BLP therefore attains the minimax value in equation (\ref{eq:appendix_rho_minimax_combined}) under every distribution in $\mathcal{P}_i$, with the joint Gaussian least favorable by the same application of Theorem 2.1 of \citet{soloviov2000} used in Part 1. \hfill $\square$

\vspace{1pc}

\clearpage

\section{Appendix: Robustness}
\label{sec:appendix_robustness}

\begin{table}[h!]
    \centering
    \caption{Forecast information using a single replicate}
    \label{tab:single_replicate}
    {\footnotesize
    \begin{tabular}{llccc}
    \toprule
    Model & Examples & Five replicates & One replicate & Difference \\
    \midrule
    Lower-capability model & No Examples & 0.15 & 0.17 & $-0.01$ \\
     & & [0.01, 0.43] & [0.02, 0.42] & [$-0.06$, 0.03] \\[4pt]
    Lower-capability model & With Examples & 0.38 & 0.33 & 0.05 \\
     & & [0.05, 0.73] & [0.04, 0.70] & [$-0.01$, 0.10] \\[4pt]
    Higher-capability model & No Examples & 0.41 & 0.39 & 0.03 \\
     & & [0.06, 0.74] & [0.03, 0.74] & [$-0.03$, 0.15] \\[4pt]
    Higher-capability model & With Examples & 0.43 & 0.39 & 0.04 \\
     & & [0.05, 0.77] & [0.05, 0.71] & [0.00, 0.06] \\
    \bottomrule
\end{tabular}

    }
    \vspace{0.1pc}
    {\flushleft \scriptsize
    \begin{spacing}{0.95}
        Notes: This table reports forecast information using the five-replicate average, as in Table \ref{tab:model_training}, and using a single replicate (the first) per test-treatment. ``Difference'' is the five-replicate estimate minus the one-replicate estimate.
    \end{spacing}}
\end{table}

\begin{table}[h!]
    \centering
    \caption{Forecast information including low-quality descriptions}
    \label{tab:model_training_incl_low_quality}
    {\footnotesize
    \begin{tabular}{lccc}
    \toprule
    \multicolumn{4}{c}{\emph{Panel A: Correlation Corr$(\hat{\Delta}_i, \hat{\Delta}_{iA})$}} \\
    \midrule
     & No Examples & With Examples & Difference \\
    \cmidrule(lr){2-3}
    Lower-capability model & 0.35 & 0.56 & 0.21 \\
     & [0.10, 0.64] & [0.19, 0.83] & [0.08, 0.28] \\[4pt]
    Higher-capability model & 0.55 & 0.60 & 0.05 \\
     & [0.22, 0.80] & [0.19, 0.85] & [$-0.08$, 0.12] \\[4pt]
    \cmidrule{1-4}
    Difference & 0.20 & 0.04 & $-0.16$ \\
     & [0.10, 0.28] & [$-0.03$, 0.08] & [$-0.25$, $-0.07$] \\
    \midrule
    \multicolumn{4}{c}{\emph{Panel B: Forecast information $\hat{\rho}_A$}} \\
    \midrule
     & No Examples & With Examples & Difference \\
    \cmidrule(lr){2-3}
    Lower-capability model & 0.15 & 0.38 & 0.23 \\
     & [0.02, 0.44] & [0.06, 0.73] & [0.04, 0.36] \\[4pt]
    Higher-capability model & 0.36 & 0.43 & 0.07 \\
     & [0.08, 0.69] & [0.06, 0.78] & [$-0.07$, 0.18] \\[4pt]
    \cmidrule{1-4}
    Difference & 0.21 & 0.05 & $-0.16$ \\
     & [0.06, 0.34] & [$-0.03$, 0.12] & [$-0.28$, $-0.05$] \\
    \bottomrule
\end{tabular}

    }
    \vspace{0.1pc}
    {\flushleft \scriptsize
    \begin{spacing}{0.95}
        Notes: This table parallels Table \ref{tab:model_training} but includes the test-treatments with low-quality descriptions that are excluded from our main analysis sample.
    \end{spacing}}
\end{table}

\begin{table}[h!]
    \centering
    \caption{Maximum likelihood estimates of forecast information}
    \label{tab:model_training_mle}
    {\footnotesize
    \begin{tabular}{lccc}
    \toprule
     & No Examples & With Examples & Difference \\
    \cmidrule(lr){2-3}
    Lower-capability model & 0.22 & 0.56 & 0.34 \\
     & [0.03, 0.49] & [0.13, 0.90] & [0.09, 0.59] \\[4pt]
    Higher-capability model & 0.60 & 0.63 & 0.03 \\
     & [0.16, 0.91] & [0.12, 1.10] & [$-0.11$, 0.23] \\[4pt]
    \cmidrule{1-4}
    Difference & 0.38 & 0.07 & $-0.31$ \\
     & [0.12, 0.65] & [$-0.04$, 0.24] & [$-0.45$, $-0.13$] \\
    \bottomrule
\end{tabular}

    }
    \vspace{0.1pc}
    {\flushleft \scriptsize
    \begin{spacing}{0.95}
        Notes: This table parallels Table \ref{tab:model_training}, with $(\mu, \sigma^2)$ estimated by maximum likelihood assuming $G$ is normal, rather than by the method of moments.
    \end{spacing}}
\end{table}

\begin{figure}[h!]
    \centering
    \caption{Share of test-treatments citing a specific historical product change in forecast reasoning}
    \label{fig:reasoning_citation}
    \includegraphics[width=0.5\textwidth]{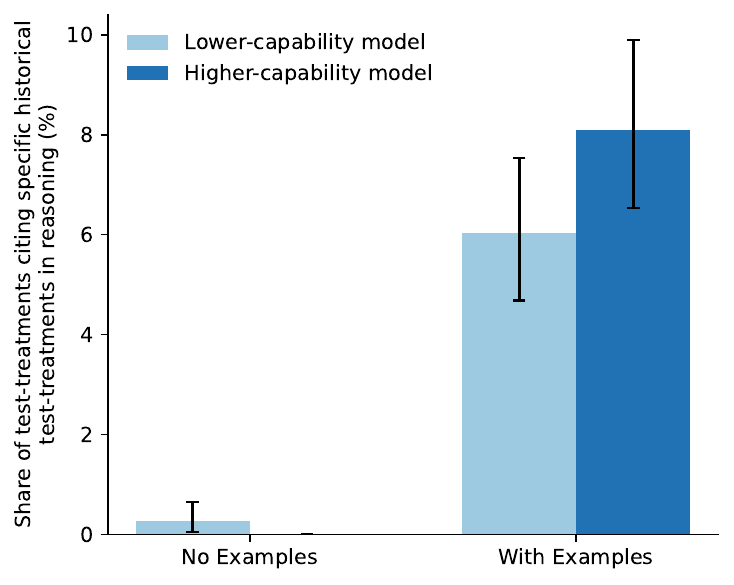}
    \vspace{-0.25pc}
    {\flushleft \scriptsize
    \begin{spacing}{0.95}
        Notes: This figure presents the share of test-treatments (first replicate) whose forecast reasoning cites a specific historical product change by model and example condition. Error bars are 95 percent confidence intervals based on a Bayesian bootstrap with 2{,}000 replicates.
    \end{spacing}}
\end{figure}

\begin{table}[h!]
    \centering
    \caption{Placebo check: forecasts based on a mismatched description}
    \label{tab:placebo_comparison}
    {\footnotesize
    \begin{tabular}{llccc}
    \toprule
    \multicolumn{5}{c}{\emph{Panel A: Correlation Corr$(\hat{\Delta}_i, \hat{\Delta}_{iA})$}} \\
    \midrule
     & & Real ($N=1{,}543$) & Placebo & Difference \\
    \midrule
    Lower-capability model & No Examples & 0.36 & $-0.00$ & 0.36 \\
     & & [0.09, 0.63] & [$-0.03$, 0.02] & [0.09, 0.63] \\[4pt]
    Lower-capability model & With Examples & 0.57 & $-0.01$ & 0.58 \\
     & & [0.18, 0.83] & [$-0.06$, 0.03] & [0.20, 0.82] \\[4pt]
    Higher-capability model & No Examples & 0.59 & $-0.01$ & 0.60 \\
     & & [0.20, 0.83] & [$-0.04$, 0.02] & [0.21, 0.85] \\[4pt]
    Higher-capability model & With Examples & 0.60 & 0.00 & 0.60 \\
     & & [0.18, 0.85] & [$-0.04$, 0.03] & [0.19, 0.84] \\
    \midrule
    \multicolumn{5}{c}{\emph{Panel B: Forecast information $\hat{\rho}_A$}} \\
    \midrule
     & & Real ($N=1{,}543$) & Placebo & Difference \\
    \midrule
    Lower-capability model & No Examples & 0.15 & 0.000 & 0.15 \\
     & & [0.01, 0.43] & [0.000, 0.001] & [0.01, 0.43] \\[4pt]
    Lower-capability model & With Examples & 0.38 & 0.000 & 0.38 \\
     & & [0.05, 0.73] & [0.000, 0.005] & [0.05, 0.73] \\[4pt]
    Higher-capability model & No Examples & 0.41 & 0.000 & 0.41 \\
     & & [0.06, 0.74] & [0.000, 0.002] & [0.06, 0.74] \\[4pt]
    Higher-capability model & With Examples & 0.43 & 0.000 & 0.43 \\
     & & [0.05, 0.77] & [0.000, 0.003] & [0.05, 0.77] \\
    \bottomrule
\end{tabular}

    }
    \vspace{0.1pc}
    {\flushleft \scriptsize
    \begin{spacing}{0.95}
        Notes: This table presents estimates of forecast information under real versus placebo descriptions by model and example condition. ``Real'' reproduces Table \ref{tab:model_training}. ``Placebo'' replaces each treatment's description with an unrelated treatment's description. ``Difference'' is Real minus Placebo. 95 percent confidence intervals in brackets are based on a Bayesian bootstrap with 2{,}000 replicates.
    \end{spacing}}
\end{table}

\begin{table}[h!]
    \centering
    \caption{Concentration of variance of true values and the forecast-estimate correlation}
    \label{tab:correlation_concentration}
    {\footnotesize
    \begin{tabular}{llcccc}
    \toprule
    \multicolumn{6}{c}{\emph{Panel A: Variance of true values}} \\
    \midrule
     & & $\hat{\sigma}^2$ & Top 1\% & Top 2\% & Top 5\% \\
     & & 0.35 & 83\% & 87\% & 90\% \\
    \midrule
    \multicolumn{6}{c}{\emph{Panel B: Forecast-estimate correlation}} \\
    \midrule
    Model & Examples & Corr & Top 1\% & Top 2\% & Top 5\% \\
    Lower-capability model & No Examples & 0.36 & 94\% & 94\% & 97\% \\
    Lower-capability model & With Examples & 0.57 & 95\% & 95\% & 98\% \\
    Higher-capability model & No Examples & 0.59 & 94\% & 95\% & 97\% \\
    Higher-capability model & With Examples & 0.60 & 95\% & 95\% & 98\% \\
    \bottomrule
\end{tabular}

    }
    \vspace{0.1pc}
    {\flushleft \scriptsize
    \begin{spacing}{0.95}
        Notes: This table presents the concentration of $\hat{\sigma}^2$ (Panel A, in percentage-points squared) and of the correlation in Table \ref{tab:model_training} (Panel B) among the largest-impact test-treatments. Both decompose exactly into a sum of per-test-treatment terms: $\hat{\sigma}^2 = \sum_{i=1}^N \left[(\hat{\Delta}_i - \bar{\hat{\Delta}})^2/(N-1) - \tau_i^2/N\right]$, and $\widehat{\text{Corr}}(\hat{\Delta}_i, \hat{\Delta}_{iA}) = \sum_{i=1}^N z_{\hat{\Delta}_i} z_{\hat{\Delta}_{iA}}/(N-1)$, where $z_{\hat{\Delta}_i}$ and $z_{\hat{\Delta}_{iA}}$ are each standardized by their own sample mean and standard deviation. Each column reports the cumulative sum of these terms among the test-treatments with the largest A/B-test-only BLP in absolute value, as a share of the total.
    \end{spacing}}
\end{table}

\begin{table}[h!]
    \centering
    \caption{Spearman rank correlation by model and example condition}
    \label{tab:spearman}
    {\footnotesize
    \begin{tabular}{llcc}
    \toprule
    \multicolumn{4}{c}{\emph{Panel A: Full sample}} \\
    \midrule
    Model & Examples & $N$ & Spearman $\hat{\rho}$ \\
    \midrule
    Lower-capability model & No Examples & 1{,}543 & 0.07 \\
     & & & [0.00, 0.13] \\[4pt]
    Lower-capability model & With Examples & 1{,}543 & 0.10 \\
     & & & [0.03, 0.16] \\[4pt]
    Higher-capability model & No Examples & 1{,}543 & 0.05 \\
     & & & [$-0.01$, 0.12] \\[4pt]
    Higher-capability model & With Examples & 1{,}543 & 0.09 \\
     & & & [0.02, 0.15] \\
    \midrule
    \multicolumn{4}{c}{\emph{Panel B: Nonzero forecasts only}} \\
    \midrule
    Model & Examples & $N$ & Spearman $\hat{\rho}$ \\
    \midrule
    Lower-capability model & No Examples & 786 & 0.11 \\
     & & & [0.01, 0.20] \\[4pt]
    Lower-capability model & With Examples & 1{,}414 & 0.10 \\
     & & & [0.03, 0.17] \\[4pt]
    Higher-capability model & No Examples & 1{,}360 & 0.06 \\
     & & & [$-0.00$, 0.14] \\[4pt]
    Higher-capability model & With Examples & 1{,}526 & 0.09 \\
     & & & [0.02, 0.15] \\
    \bottomrule
\end{tabular}

    }
    \vspace{0.1pc}
    {\flushleft \scriptsize
    \begin{spacing}{0.95}
        Notes: This table presents estimates of forecast performance as measured by Spearman rank correlation by model and example condition. In Panel A, the sample is all test-treatments. In Panel B, the sample is test-treatments with a nonzero forecast. 95 percent confidence intervals in brackets are based on a Bayesian bootstrap with 2{,}000 replicates.
    \end{spacing}}
\end{table}

\begin{table}[h!]
    \centering
    \caption{Value of the forecasts in decision making, by launch rate}
    \label{tab:value_appendix}
    {\footnotesize
    \begin{tabular}{llcc}
    \toprule
    \multicolumn{4}{c}{\emph{Panel A: Launch rate = 10\%}} \\
    \midrule
    Model & Examples & Change from & Equivalent sample \\
     & & forecast & size increase \\
    \cmidrule(lr){3-4}
    Lower-capability model & No Examples & $+0.57$\% & 6.8\% \\
    Lower-capability model & With Examples & $+1.83$\% & 24.5\% \\
    Higher-capability model & No Examples & $+2.05$\% & 27.9\% \\
    Higher-capability model & With Examples & $+2.20$\% & 30.4\% \\
    \midrule
    \multicolumn{4}{c}{\emph{Panel B: Launch rate = 20\%}} \\
    \midrule
    Model & Examples & Change from & Equivalent sample \\
     & & forecast & size increase \\
    \cmidrule(lr){3-4}
    Lower-capability model & No Examples & $+0.56$\% & 8.7\% \\
    Lower-capability model & With Examples & $+1.70$\% & 30.2\% \\
    Higher-capability model & No Examples & $+1.89$\% & 34.1\% \\
    Higher-capability model & With Examples & $+2.02$\% & 37.1\% \\
    \midrule
    \multicolumn{4}{c}{\emph{Panel C: Launch rate = 30\%}} \\
    \midrule
    Model & Examples & Change from & Equivalent sample \\
     & & forecast & size increase \\
    \cmidrule(lr){3-4}
    Lower-capability model & No Examples & $+0.52$\% & 10.3\% \\
    Lower-capability model & With Examples & $+1.50$\% & 34.4\% \\
    Higher-capability model & No Examples & $+1.64$\% & 38.7\% \\
    Higher-capability model & With Examples & $+1.75$\% & 41.9\% \\
    \bottomrule
\end{tabular}

    }
    \vspace{0.1pc}
    {\flushleft \scriptsize
    \begin{spacing}{0.95}
        Notes: This table presents the decision-making results from Table \ref{tab:value} (Panel B) at launch rates of 10, 20, and 30 percent.
    \end{spacing}}
\end{table}

\begin{table}[h!]
    \centering
    \caption{Forecast information by description quality}
    \label{tab:medium_high_quality}
    {\footnotesize
    \begin{tabular}{llccc}
    \toprule
    Model & Examples & Medium ($N=632$) & High ($N=911$) & Difference \\
    \midrule
    Lower-capability model & No Examples & 0.01 & 0.25 & 0.24 \\
     & & [0.00, 0.07] & [0.02, 0.56] & [0.01, 0.55] \\[4pt]
    Lower-capability model & With Examples & 0.15 & 0.46 & 0.31 \\
     & & [0.01, 0.40] & [0.05, 0.79] & [$-0.17$, 0.67] \\[4pt]
    Higher-capability model & No Examples & 0.16 & 0.49 & 0.33 \\
     & & [0.01, 0.47] & [0.06, 0.80] & [$-0.21$, 0.70] \\[4pt]
    Higher-capability model & With Examples & 0.08 & 0.55 & 0.47 \\
     & & [0.01, 0.26] & [0.06, 0.84] & [$-0.02$, 0.76] \\
    \bottomrule
\end{tabular}

    }
    \vspace{0.1pc}
    {\flushleft \scriptsize
    \begin{spacing}{0.95}
        Notes: This table parallels Table \ref{tab:model_training} but reports forecast information separately for medium- and high-quality descriptions within our main analysis sample.
    \end{spacing}}
\end{table}

\begin{table}[h!]
    \centering
    \caption{Sign alignment between forecasts and A/B test estimates}
    \label{tab:sign_alignment}
    {\footnotesize
    \begin{tabular}{llcc}
    \toprule
    \multicolumn{4}{c}{\emph{Panel A: Full sample}} \\
    \midrule
    Model & Examples & $N$ & Sign alignment (\%) \\
    \midrule
    Lower-capability model & No Examples & 1{,}543 & 50.6 \\
     & & & [47.9, 53.4] \\[4pt]
    Lower-capability model & With Examples & 1{,}543 & 51.5 \\
     & & & [48.6, 54.1] \\[4pt]
    Higher-capability model & No Examples & 1{,}543 & 51.0 \\
     & & & [48.3, 53.9] \\[4pt]
    Higher-capability model & With Examples & 1{,}543 & 50.9 \\
     & & & [48.2, 53.7] \\
    \midrule
    \multicolumn{4}{c}{\emph{Panel B: Nonzero forecasts only}} \\
    \midrule
    Model & Examples & $N$ & Sign alignment (\%) \\
    \midrule
    Lower-capability model & No Examples & 786 & 53.8 \\
     & & & [49.8, 57.7] \\[4pt]
    Lower-capability model & With Examples & 1{,}414 & 51.9 \\
     & & & [48.9, 55.1] \\[4pt]
    Higher-capability model & No Examples & 1{,}360 & 51.5 \\
     & & & [48.6, 54.6] \\[4pt]
    Higher-capability model & With Examples & 1{,}526 & 51.2 \\
     & & & [48.4, 54.1] \\
    \bottomrule
\end{tabular}

    }
    \vspace{0.1pc}
    {\flushleft \scriptsize
    \begin{spacing}{0.95}
        Notes: This table presents estimates of forecast performance as measured by sign alignment by model and example condition. Sign alignment is defined as the share of test-treatments for which the forecast and the A/B test estimate are either both nonnegative or both negative, treating a value of exactly zero as nonnegative. In Panel A, the sample is all test-treatments, so forecasts of exactly zero are not mechanically counted as disagreements. In Panel B, the sample is test-treatments with a nonzero forecast. 95 percent confidence intervals in brackets are based on a Bayesian bootstrap with 2{,}000 replicates.
    \end{spacing}}
\end{table}

\end{document}